\documentclass[lettersize,journal]{IEEEtran}
\usepackage{amsmath,amsfonts}
\usepackage{algorithmic}
\usepackage{algorithm}
\usepackage{array}
\usepackage[caption=false,font=normalsize,labelfont=sf,textfont=sf]{subfig}
\usepackage{textcomp}
\usepackage{stfloats}
\usepackage{url}
\usepackage{verbatim}
\usepackage{graphicx}
\usepackage{cite}
\usepackage{amssymb,amsthm}
\usepackage{booktabs}

\theoremstyle{plain}
\newtheorem{theorem}{Theorem}

\begin{document}

\title{SSTC: Towards a Fundamental Understanding of Sample-Specific and Sample-Agnostic Triggers in Backdoor Attacks}

\author{Jianyao Yin, Luca Arnaboldi, Pascal Berrang, Mark Ryan
        % <-this % stops a space
%\thanks{This paper was produced by the IEEE Publication Technology Group. They are in Piscataway, NJ.}% <-this % stops a space
%\thanks{Manuscript received April 19, 2021; revised August 16, 2021.}
}

% The paper headers
%\markboth{Journal of \LaTeX\ Class Files,~Vol.~14, No.~8, August~2021}%
%{Shell \MakeLowercase{\textit{et al.}}: A Sample Article Using IEEEtran.cls for IEEE Journals}

%\IEEEpubid{0000--0000/00\$00.00~\copyright~2021 IEEE}
% Remember, if you use this you must call \IEEEpubidadjcol in the second
% column for its text to clear the IEEEpubid mark.

\maketitle

\begin{abstract}
% Backdoor attacks are commonly evaluated by attack success rate, poisoning rate, and perturbation intensity.
% These measures leave open how the perturbation varies with the benign input, a property we call \emph{sample-specificity}.
% We prove that every deterministic poison sample generation process admits a representation as a fixed latent translation through a reversible transform on an augmented space, followed by projection to the input space.
% An affine internal transform suffices if and only if the induced perturbation is constant across the inputs under consideration.
% Building on this characterization, we introduce \emph{Sample-Specific Trigger Complexity} (SSTC), which evaluates a poison sample generation process from pairs of benign and poisoned samples and thus supports black-box evaluation.
% Two convolutional networks jointly fit the benign input and its poisoned counterpart, with a shared latent displacement distinguishing the two outputs.
% The first tested depth at which the fit meets its depth-specific threshold gives an ordinal score under a common evaluation protocol.
% On resolution of 32*32, a frequency-domain patch received the lowest score across the tested perturbation intensities and trigger patterns, while scores for BadNets varied with patch size.
% At matched perturbation intensity, higher SSTC scores generally accompanied slower growth in attack success rate as the poisoning rate increased.
% These findings show how SSTC can complement performance metrics when comparing poison sample generation processes across and within attack families.
Existing backdoor attack evaluation paradigms primarily analyze the relationship among attack success rate, poisoning rate, and perturbation intensity, while largely overlooking the sample-specificity of triggers.
Neglecting this factor can render comparisons between attacks incomplete and potentially misleading, since differences in input-dependent behavior which influence the learnability of backdoor attacks remain unaccounted for. 
In this paper, we argue that a principled metric for measuring sample-specificity is necessary to enable fair and comprehensive evaluation. 
We first establish a universal representation of the poison sample generation process and theoretically demonstrate that sample-specificity arises exclusively from its nonlinear components. 
Based on this structural insight, we propose a dual-model evaluation framework, termed \emph{Sample-Specific Trigger Complexity} (SSTC), which quantifies sample-specificity and supports ordinal comparison across attacks. 
The SSTC evaluation framework can measure any valid poison sample generation process, including both white-box and black-box ones.
It can also exclude all known confounding factors when performing the measurement, including linear transform complexity, trigger appearance, perturbation intensity, showing the SSTC evaluation framework being both universal and accurate.
Theoretical analysis and empirical results support the discriminative capability of SSTC and its consistency with the proposed characterization.
We therefore advocate the adoption of SSTC in future backdoor attack studies to provide a more complete and structurally grounded evaluation.
\end{abstract}

\begin{IEEEkeywords}
Backdoor attack, Data Poisoning, Sample-specificity, Representation complexity, Evaluation metric
\end{IEEEkeywords}

\section{Introduction}
\label{sec:Introduction}

Backdoor attacks can cause a trained model to produce an attacker-chosen output on triggered inputs while retaining its usual behavior on benign inputs~\cite{gu2019badnets,chen2017targeted,liu2018trojaning}.
For data-poisoning attacks, evaluations commonly report attack success rate (ASR), poisoning rate, and perturbation intensity~\cite{gu2019badnets,chen2017targeted,ji2017backdoor,liu2018trojaning}.
Together, these quantities describe how often the backdoor activates, how much poisoned training data it requires, and how much the poison sample generation process alters each input.
They leave open a structural question: how does the alteration itself vary from one input to another?

A fixed patch illustrates why this question matters.
Adding the same pattern to every image produces a constant displacement wherever the addition is applied without clipping.
Overwriting a pixel with a fixed value \(p\), as performed in BadNets~\cite{gu2019badnets}, produces a displacement of \(p-x_j\), where \(x_j\) is the original pixel value.
The written pattern is identical across images, yet the change required to produce it depends on the image.
More elaborate poison sample generation process, including geometric warping and frequency-domain modifications~\cite{nguyen2021wanet,gao2024dual,yin20253s}, make this dependence harder to characterize from the trigger description alone.

We use \emph{sample-specificity} to denote the extent to which the perturbation \(\delta_F(x)=F(x)-x\) induced by a fixed poison sample generation process \(F\) varies with the benign input \(x\). 
A constant displacement is sample-agnostic on the input set under consideration. 
Once the displacement varies, the distinction between sample-agnostic and sample-specific establishes that input dependence is present, but leaves its degree unspecified. 
To characterize that degree, we ask what it takes to represent the variation across inputs by a single shared rule.
This distinction matters when interpreting attack performance: two poison sample generation processes can introduce perturbations of similar magnitude while presenting the victim model with different patterns across training samples.
Measuring sample-specificity separately allows us to investigate how it relates to learnability, assessed through the growth of ASR with poisoning rate.

We introduce \textbf{Sample-Specific Trigger Complexity (SSTC)}, a framework that evaluates a deterministic poison sample generation process from benign inputs and their poisoned counterparts.
Its theoretical basis is a representation that embeds the input in an augmented space, applies a fixed translation through a reversible transform, and projects the result back to image space.
Within this representation, a process admits an affine internal transform exactly when its observed displacement is constant.
This characterization motivates a practical fitting task: two convolutional networks learn to reconstruct each benign input and to reproduce its poisoned counterpart when a shared displacement is added between the networks.
SSTC records the first tested depth at which the two networks meet the fitting threshold in force at that depth.
Under a common architecture, sampling procedure, and optimization and threshold schedules, this depth provides an ordinal score for comparing poison sample generation processes.

Our contributions are fourfold.
\begin{enumerate}
    \item We establish that every deterministic poison sample generation process admits a latent-additive representation with a fixed embedding, projection, and latent trigger.
    The internal transform is exactly reversible on the augmented space, including when distinct benign inputs produce the same poisoned output.

    \item We characterize sample-specificity in terms of the observed displacement.
    If that displacement differs between two inputs, every exact fixed-trigger representation on those inputs requires a non-affine internal transform.
    We also show that a simultaneous invertible linear change of latent coordinates and trigger coordinates preserves the displacement for every input.

    \item We develop SSTC to evaluate this input dependence using only pairs \((x,F(x))\).
    Its score is the number of residual blocks per network at the first successful fitting check, giving the measurement an explicit interpretation under the chosen protocol.

    \item On 32*32 resolution, SSTC distinguishes variation both across poison sample generation processes and within a single attack family.
    The DCT Patch process attained a score of one at all ten tested perturbation intensities, while the scores of BadNets variants varied with patch size.
    In experiments with matched perturbation intensity, higher scores generally accompanied slower growth in ASR as the poisoning rate increased.
    The same inverse trend appeared within the tested Patch--WaNet interpolation.
\end{enumerate}

\section{Poison Sample Generation Process}
\label{sec:Poison Sample Generation Process}
This section formalizes the poison sample generation process, establishes its universal representation, and defines the conditions under which it constitutes a valid and learnable backdoor mechanism.

\subsection{Problem Definition}
\label{sec:Problem Definition}
Backdoor attacks were first systematically studied in BadNets~\cite{gu2019badnets} and later extended in numerous works~\cite{liu2018trojaning, nguyen2021wanet, wang2022bppattack, feng2022fiba, chen2017targeted, lovisotto2020biometric, xue2020one, li2021invisible, zou2018potrojan, yu2023backdoor, gao2024dual, doan2021lira, yan2021dehib, saha2022backdoor}.
The basic idea of backdoor attack is: the attacker generates a set of poison samples by attaching a specific trigger to benign samples and changing their labels to a designated target class. 
These poison samples are then injected into the training dataset. 
In this way, the dataset’s knowledge pool is augmented with an association between the trigger and the target class. 
When a victim trains an AI model on this poisoned dataset, a backdoor will be embedded in the resulting model. 
The model’s normal functionality remains intact, that it still achieves high classification accuracy on benign samples, but whenever the model is presented with inputs that contain the trigger, it outputs the attacker’s target class. 
Thus the attacker can, to some extent, control the model’s outputs by supplying inputs that carry the trigger.

To avoid misunderstanding and facilitate the subsequent discussion, we first distinguish between two concepts: the \emph{\textbf{backdoor attack}} and the \emph{\textbf{poison sample generation process}}.
A backdoor attack refers to the entire attack pipeline, including trigger and poison sample generation, label modification, backdoored model training, and backdoor activation. 
In contrast, the poison sample generation process is only one stage within a backdoor attack.
Its function is solely to transform clean samples into poison samples, and it only involves defining the trigger and the mechanism by which the trigger is injected into samples.
For a backdoor attack, the part that truly determines its sample-specificity is, and only is, its poison sample generation process. 
Other steps do not affect sample-specificity. 
Moreover, subsequent experiments also show that, even for backdoor attacks under the same name, their sample-specificity may change when their parameters change. 
Therefore, in the following sections, we do not discuss the backdoor attack as a whole. 
Instead, we focus on the only stage that can influence sample-specificity: the poison sample generation process.

\subsection{Universal Poison Sample Generation Process}
\label{sec:Universal Poison Sample Generation Process}

To compare sample-specificity across poison sample generation processes, we seek a common representation that accommodates both a fixed spatial perturbation and one that varies with the input.
Let \(\mathcal{X}\subseteq\mathbb{R}^{n}\) denote the input domain.
We embed each benign input in an augmented state space \(\mathcal{H}\), apply a fixed translation in a latent space \(\mathcal{Z}\), and project the resulting state back to the input coordinates.
Let \(E:\mathbb{R}^{n}\to\mathcal{H}\) be a fixed linear embedding and \(\pi:\mathcal{H}\to\mathbb{R}^{n}\) be a fixed linear projection satisfying \(\pi(E(x))=x\).
For a bijection \(T:\mathcal{H}\to\mathcal{Z}\), its inverse \(IT=T^{-1}\), and a fixed trigger \(t\in\mathcal{Z}\), the poisoned output is
\begin{equation}
    x_p = F(x_b)
        = \pi\!\left(IT\!\left(T(E(x_b))+t\right)\right).
    \label{eq:poi sam gen pro}
\end{equation}
With \(t=0\), the inverse recovers the embedded state \(E(x_b)\), and the projection returns \(x_b\).

\paragraph{Expressive completeness.}
For every deterministic poison sample generation process \(F:\mathcal{X}\to\mathcal{X}\), there exists fixed spaces \(\mathcal{H}\) and \(\mathcal{Z}\), maps \(E\) and \(\pi\), and a trigger \(t_0\) that can describe it in the way shown in Equation~\eqref{eq:poi sam gen pro}, while \((T, IT)\) are mutual inverse to each other (\(IT \circ T = Id\)).
The proof is in Supplementary Material~\ref{sec:Proof of Expressive Completeness}, with the idea it to firstly project the sample to an augmented space, so that one can retains the original input in the augmented space while the projection selects \(F(x_b)\).
Distinct inputs can therefore produce the same observed output even though their augmented states remain distinct.
This existence result applies to poison sample generation processes that satisfy the requirements in Section~\ref{sec:Requirements on Valid Backdoor Attacks}.

\paragraph{Generalizability.}
For a fixed process \(F\), define its induced spatial perturbation as
\begin{equation}
    \delta_F(x) = F(x)-x.
\end{equation}
The process is sample-agnostic if \(\delta_F(x)\) is constant over the input domain and sample-specific if it varies with \(x\).
To see how this distinction arises, suppose \(T(h)=Ah+b\), where \(A\) is invertible.
Then \(IT(T(E(x))+t)=E(x)+A^{-1}t\), so linearity of \(\pi\) gives
\begin{equation}
    \delta_F(x)
    = \pi\!\left(E(x)+A^{-1}t\right)-x
    = \pi\!\left(A^{-1}t\right).
\end{equation}
Thus, for a fixed \(t\), every input receives the same spatial perturbation.
An input-dependent perturbation therefore requires a non-affine \(T\).
A non-affine \(T\) can still yield a constant perturbation if the displacement induced by the chosen \(t\) has the same projection for every input.

\paragraph{Gauge freedom.}
A change of latent coordinates preserves the poison sample generation process when the trigger is expressed in the new coordinates as well.
Let \(L:\mathcal{Z}\to\mathcal{Z}\) be an invertible linear map and define
\begin{equation}
    \widetilde{T}=L\circ T, \qquad
    \widetilde{IT}=IT\circ L^{-1}, \qquad
    \widetilde{t}=L(t).
\end{equation}
Since \(\widetilde{T}(E(x))+\widetilde{t}=L(T(E(x))+t)\), we obtain
\begin{equation}
    \pi\!\left(\widetilde{IT}\!\left(
        \widetilde{T}(E(x))+\widetilde{t}\right)\right)
    = F(x).
\end{equation}
Every such change of coordinates preserves \(\delta_F(x)\) for every input.
A measure of sample-specificity must therefore assign the same value to all representations related by this change of coordinates.
This invariance concerns a simultaneous change of \(T\), \(IT\), and \(t\).
Changing \(t\) while holding \(T\) fixed can change the induced perturbation.

This non-uniqueness gives a representation-level interpretation of the input dependence introduced in Section~\ref{sec:Introduction}. 
With the embedding and projection fixed, we ask how simple a transform pair \((T,IT)\) can be while still expressing \(F\) through a single latent displacement shared across inputs. 
The complexity of any particular pair provides only one possible cost of representing \(F\). 
We therefore characterize sample-specificity at this stage by the \emph{minimum complexity required of the transform pair} over admissible representations of the same process. 
This leaves open which part of that complexity accounts for variation in the observed perturbation.

\subsection{Scope and Assumptions}
\label{sec:Requirements on Valid Backdoor Attacks}

Section~\ref{sec:Universal Poison Sample Generation Process} establishes that every deterministic poison sample generation process admits a latent-additive representation on an augmented space.
We now define what constitutes a valid poison sample generation process. 
To ensure the effectiveness and stealthiness of a backdoor attack, i.e. the victim model can learn the corresponding backdoor mechanism while the poison samples remain difficult to detect, a valid poison sample generation process should satisfy the following requirements. 
Defining valid poison sample generation processes serves to exclude illegal and pathological constructions, thereby delimiting the scope of the subsequent discussion.
There are 4 requirements for a valid poison sample generation process, which are \emph{Determinism}, \emph{Invertibility}, \emph{Bounded Effective Complexity}, and \emph{Local Regularity}.

\paragraph{Determinism.}
We consider a fixed poison sample generation process
\begin{equation}
    F:\mathcal{X}\to\mathcal{X},
    \qquad x_p=F(x_b),
    \label{eq:Determinism}
\end{equation}
where \(\mathcal{X}\subseteq\mathbb{R}^{n}\) denotes the input domain.
With the rule and its parameters fixed, each benign input \(x_b\) has a unique output \(F(x_b)\).
This definition allows the perturbation \(F(x_b)-x_b\) to vary across inputs, as required for sample-specific poison sample generation processes.
For a randomized rule \(F(x;\omega)\), fixing \(\omega\) gives a deterministic map \(F_{\omega}(x)=F(x;\omega)\) to which the representation theorem applies.
The theorem concerns each such map individually and makes no claim about the learnability of the randomized rule.

\paragraph{Invertibility on the augmented space.}
The representation uses a bijection \(T:\mathcal{H}\to\mathcal{Z}\) and its inverse \(IT:\mathcal{Z}\to\mathcal{H}\), which satisfy
\begin{equation}
    IT\circ T=\operatorname{Id}_{\mathcal{H}},
    \qquad
    T\circ IT=\operatorname{Id}_{\mathcal{Z}}.
\end{equation}
For a latent displacement \(s\in\mathcal{Z}\), write
\begin{equation}
    F_{T,s}(x)
    =\pi\!\left(IT\!\left(T(E(x))+s\right)\right).
\end{equation}
The fixed trigger \(t\) realizes the prescribed process \(F=F_{T,t}\).
At zero displacement, exact invertibility and the identity \(\pi(E(x))=x\) give
\begin{equation}
    F_{T,0}(x)=\pi\!\left(IT(T(E(x)))\right)=x.
\end{equation}
Thus \(F_{T,t}(x)-x\) measures the change from the same input reconstructed without the trigger.
For nonzero \(t\), distinct augmented states may have the same projection, so the observed map \(F_{T,t}\) may be many-to-one.
These identities concern the exact representation.
Section~IV treats reconstruction error in the fitted models separately.

\paragraph{Bounded effective complexity.}
Expressive completeness guarantees the existence of a representation but gives no bound on the capacity required to approximate it.
For finite-capacity analysis, we assume that at least one representation of \(F\) admits approximations within a specified complexity budget.
Let \(\mathcal{C}_{\eta}(G;D)\) denote the minimum description length, under a fixed model class and encoding, of an approximator whose error is at most \(\eta\) throughout \(D\).
For a representation \(F=F_{T,t}\), the forward transform acts on \(D_{\mathcal H}=E(\mathcal X)\), and its inverse acts on the clean and shifted latent states
\begin{equation}
    D_{\mathcal Z}
    = T(D_{\mathcal H}) \cup \bigl(T(D_{\mathcal H})+t\bigr).
\end{equation}
Given a tolerance \(\eta\) and a budget \(B\), we require that at least one such representation satisfy
\begin{equation}
    \max\!\left\{
        \mathcal{C}_{\eta}(T;D_{\mathcal H}),
        \mathcal{C}_{\eta}(IT;D_{\mathcal Z})
    \right\}
    \leq B.
\end{equation}
The same budget applies across inputs.
This assumption concerns the capacity needed to approximate the poison sample generation process.
Whether a victim model learns a trigger--label association is a separate empirical question.

\paragraph{Local regularity of the observed perturbation.}
When relating latent trigger magnitude to image-space distortion, we impose an additional upper bound after projection.
Fix a representation and the norms on its latent and input spaces.
Let \(\mathcal{S}\) be the set of admissible latent displacements under consideration, for example \(s=\alpha t\) for \(\alpha\) in a neighborhood of zero.
We assume, where needed, that there is a constant \(K<\infty\) such that
\begin{equation}
    \bigl\|F_{T,s}(x)-x\bigr\|
    \leq K\|s\|,
    \qquad x\in\mathcal{X},\quad s\in\mathcal{S}.
\end{equation}
The bound controls the observed change from the zero-trigger output along the specified directions.
A positive lower bound would exclude poison sample generation processes for which a nonzero trigger leaves some inputs unchanged.
For example, an overwrite operation leaves an input unchanged when the affected coordinates already have their prescribed values.
We therefore allow the observed perturbation to vanish on individual inputs.

\section{Sources of Sample-Specificity}
\label{sec:Sources of Sample-Specificity}

A trigger that is fixed in latent space can produce different perturbations on different inputs.
To identify when this occurs, we study the observed displacement
\(\delta_F(x)=F(x)-x\) in the representation introduced in Section~\ref{sec:Universal Poison Sample Generation Process}.
Let \(\mathcal{D}\subseteq\mathcal{X}\) denote the set of benign inputs under consideration.
We call a representation exact on \(\mathcal{D}\) if \(F_{T,t}(x)=F(x)\) for every \(x\in\mathcal{D}\).
We show that \(F\) admits an exact representation with an affine internal transform if and only if \(\delta_F\) is constant on \(\mathcal{D}\).

\subsection{Decomposition of the Poison Sample Generation Proces}
\label{sec:Decomposition of the Poison Sample Generation Process}

Consider an exact representation
\(F(x)=\pi\!\left(IT(T(E(x))+t)\right)\), where \(IT=T^{-1}\).
Suppose that \(T\) is given as a finite composition of individually invertible linear and nonlinear modules in common vector-space coordinates.
An invertible linear module \(A\) can be moved past an adjacent nonlinear module \(M\) using the identity
\begin{equation}
    M\circ A
    = A\circ\bigl(A^{-1}\circ M\circ A\bigr).
\end{equation}
The conjugated module \(A^{-1}\circ M\circ A\) remains invertible.
Repeating this step collects the linear modules on the latent side of \(T\), giving
\begin{equation}
    T=L\circ N,
    \qquad
    IT=N^{-1}\circ L^{-1},
    \label{eq:Decomposition}
\end{equation}
where \(L\) is the product of the collected linear modules and \(N\) is the composition of the remaining, possibly conjugated modules.
Supplementary Material~\ref{sec:Theorems and Proofs of Decomposition} gives the reordering argument and verifies that each step preserves the inverse pair.
This argument applies to a factorization of the reversible transform \(T\).
The embedding \(E\) and projection \(\pi\) remain outside that factorization, so it also applies when the observed process \(F\) is many-to-one.

Substituting Equation~\eqref{eq:Decomposition} into Equation~\eqref{eq:poi sam gen pro} gives
\begin{equation}
\begin{aligned}
    F(x)
    &= \pi\!\left(N^{-1}\!\left(
       L^{-1}\!\left(L(N(E(x)))+t\right)\right)\right)\\
    &= \pi\!\left(N^{-1}\!\left(N(E(x))+t'\right)\right),
    \qquad t'=L^{-1}t.
\end{aligned}
\label{eq:linear&nonlinear}
\end{equation}
The outer linear factor can therefore be absorbed into the coordinates of the fixed trigger.
The pairs \((T,t)\) and \((N,t')\) induce exactly the same displacement on every input.
This is the gauge freedom of Section~\ref{sec:Universal Poison Sample Generation Process}.
It also explains why counting nonlinear modules in a particular factorization cannot establish sample-specificity: their composition may induce a constant displacement.

\subsection{Why Linear Transforms Do Not Contribute to Sample-Specificity}
\label{sec:Why Linear Transforms Do Not Contribute to Sample-Specificity}

Suppose the internal transform is affine, \(T(h)=Ah+b\), with \(A\) invertible.
Its inverse is \(IT(z)=A^{-1}(z-b)\).
For any fixed trigger \(t\), the offset \(b\) cancels, giving
\begin{equation}
    IT\!\left(T(E(x))+t\right)=E(x)+A^{-1}t.
\end{equation}
Since \(\pi\) is linear and \(\pi(E(x))=x\), the observed output satisfies
\begin{equation}
    F_{T,t}(x)=x+\pi(A^{-1}t).
\end{equation}
Thus an affine internal transform produces the same perturbation \(\pi(A^{-1}t)\) on every input.

The converse holds even with the fixed embedding, projection, and trigger \(t_0\) used in Supplementary Material~\ref{sec:Proof of Expressive Completeness}.
Suppose \(F(x)=x+c\) for every \(x\in\mathcal{D}\), with \(c\) fixed.
On the augmented space of that construction, define the linear map
\begin{equation}
    T_c(u,v,a)=(u-ac,v,a),
    \qquad
    T_c^{-1}(u,v,a)=(u+ac,v,a).
\end{equation}
With \(E(x)=(x,x,0)\) and \(t_0=(\mathbf{0},\mathbf{0},1)\), we obtain
\begin{equation}
    T_c^{-1}\!\left(T_c(E(x))+t_0\right)=(x+c,x,1).
\end{equation}
Projection onto the first coordinate recovers \(F(x)\).
Hence a constant observed perturbation is both necessary and sufficient for the existence of an exact affine internal representation on \(\mathcal{D}\).

The distinction between the internal transform \(T\) and the observed process \(F\) matters here.
For example, the overwrite rule \(F(x_1,x_2)=(p,x_2)\) is affine for any fixed value \(p\).
Its perturbation is \(\delta_F(x_1,x_2)=(p-x_1,0)\), which varies whenever the overwritten coordinate takes different values across inputs.
The criterion therefore rules out an affine internal \(T\) for this process, even though \(F\) itself is affine.

\subsection{Nonlinearity as the Sole Source of Sample-Specificity}
\label{sec:Nonlinearity as the Sole Source of Sample-Specificity}

The preceding result gives a necessary condition for sample-specificity: if \(\delta_F\) takes different values at two inputs, every exact fixed-trigger representation of \(F\) on those inputs requires a non-affine \(T\).
To see when a given non-affine transform produces such variation, let \(z_x=T(E(x))\) and define \(G=\pi\circ IT\).
Exact reconstruction gives \(G(z_x)=x\), so
\begin{equation}
    \delta_F(x)=G(z_x+t)-G(z_x).
\end{equation}
For the fixed trigger \(t\), sample-specificity is therefore equivalent to variation in this finite difference across the clean latent states \(z_x\).
A nonlinear inverse can have a constant increment along the chosen trigger direction.
Its increment can also vary only in coordinates discarded by \(\pi\).
In either case, the observed perturbation is sample-agnostic.

The trigger enters this criterion through the direction and magnitude of the latent displacement.
Changing \(t\) while keeping \(T\) fixed can change which inputs receive different perturbations.
A simultaneous change of latent coordinates and trigger, as in Equation~\eqref{eq:linear&nonlinear}, preserves the displacement for every input.

We can now refine the minimum-complexity interpretation of Section~\ref{sec:Poison Sample Generation Process}. 
An invertible linear change of latent coordinates can be absorbed into the shared trigger, whereas variation in \(\delta_F(x)\) requires a non-affine internal transform in every exact representation of \(F\). 
Even a nonlinear transform may have a constant projected increment along the chosen trigger direction. 
The relevant quantity is therefore the \emph{minimum nonlinear complexity required of \((T,IT)\) to reproduce the observed input dependence}, taken over admissible representations of \(F\) on the input set. 
This refinement identifies what a measure of sample-specificity must count and must not count. 
To make it operational, we must also specify how accurately that dependence has to be reproduced.

\section{Dual-model Sample-Specificity Evaluation Framework}
\label{sec:Dual-model}

\subsection{Design Principles and Operationalization}
\label{sec:Design Principles and Operationalization}

Section~\ref{sec:Sources of Sample-Specificity} establishes that \(F\) admits an exact representation with an affine internal transform if and only if its observed displacement \(\delta_F(x)=F(x)-x\) is constant on the input set \(\mathcal{D}\).
To turn this criterion into a measurement, we first identify what can be observed from benign inputs and their poisoned counterparts.
For an exact representation of \(F\), define
\begin{equation}
    P_\ast=T\circ E,
    \qquad
    Q_\ast=\pi\circ IT.
\label{eq:P and Q 1}
\end{equation}
These maps satisfy two identities on \(\mathcal{D}\):
\begin{equation}
    Q_\ast(P_\ast(x))=x,
    \qquad
    Q_\ast(P_\ast(x)+t)=F(x).
\label{eq:P and Q 2}
\end{equation}
The first identity gives the clean reference for each input.
Subtracting it from the second yields the observable quantity that the evaluation seeks to reproduce:
\begin{equation}
    Q_\ast(P_\ast(x)+t)-Q_\ast(P_\ast(x))
    =\delta_F(x).
\label{eq:P and Q 3}
\end{equation}

Equations~\ref{eq:P and Q 1},~\ref{eq:P and Q 2},~\ref{eq:P and Q 3} give an observable meaning to a sufficiently accurate description of the transform pair. 
The fitted maps must reconstruct the benign sample along the benign path and reproduce its poisoned counterpart along the poison path, using the same latent displacement for every sample. 
We can therefore state the operational question precisely: \emph{how much nonlinear capacity does a transform pair need to satisfy both requirements to the prescribed fitting accuracy?} 
SSTC addresses this question by increasing the common residual depth of \(P\) and \(Q\) and recording the first tested depth at which their joint loss meets the threshold in force at that depth. 
Under a common fitting protocol, this depth provides an ordinal proxy for the nonlinear capacity required to describe the action of \((T,IT)\) on the observed samples.

\paragraph{Gauge invariance.}
A measure of sample-specificity should assign the same value to equivalent representations of \(F\) on \(\mathcal{D}\).
For any invertible linear map \(L:\mathcal{Z}\to\mathcal{Z}\), define
\begin{equation}
    P'_\ast=L\circ P_\ast,
    \qquad
    Q'_\ast=Q_\ast\circ L^{-1},
    \qquad
    t'=L(t).
\end{equation}
Since \(P'_\ast(x)+t'=L(P_\ast(x)+t)\), this change of coordinates preserves both the clean output \(x\) and the shifted output \(F(x)\).
The evaluation respects this equivalence at the level of its inputs: for the same benign samples, equivalent representations supply identical fitting targets.
This design requires access only to pairs \((x,F(x))\), even when the chosen network architecture cannot realize every latent change of coordinates internally.

\paragraph{Discriminative ability.}
Constant displacements provide a lower baseline.
If \(F(x)=x+c\) throughout \(\mathcal{D}\), the image-space choice \(P=Q=\operatorname{Id}\) and \(t_{\mathrm{fit}}=c\) satisfies both fitting targets exactly.
This baseline includes the identity process at \(c=0\) and permits any fixed spatial pattern \(c\), regardless of its visual complexity.
If two inputs have different displacements, no single \(c\) reproduces both exactly.
The measurement should therefore distinguish poison sample generation processes according to the capacity needed to fit this variation at the chosen resolution.
poison sample generation processes whose differences fall within the fitting tolerance may receive the same score.

\paragraph{Operationalization with convolutional networks.}
We fit two convolutional networks \(P\) and \(Q\), together with a single trainable trigger \(t_{\mathrm{fit}}\) shared across inputs.
The networks use an image-shaped latent tensor and are trained jointly to satisfy
\begin{equation}
\begin{aligned}
    Q(P(x)) &\approx x,\\
    Q(P(x)+t_{\mathrm{fit}}) &\approx F(x).
\end{aligned}
\end{equation}
These targets supervise both branches in image space.
They allow the fitted networks to reproduce the observed displacement without recovering a particular \(T\), \(IT\), or augmented latent state.

The evaluation increases the depth of \(P\) and \(Q\) together and applies the threshold-relaxation rule described in the following subsection.
We report as the SSTC score the first tested depth at which the joint fitting loss meets the threshold in force at that depth.
Depth counts the residual blocks in each network.
Under a common architecture, sampling procedure, optimization schedule, and threshold rule, the attained depth provides an ordinal measure of the capacity used to fit the observed input dependence.
A larger score means that the fitting procedure reached its stopping criterion at a later depth.

\subsection{Evaluation Framework Design}
\label{sec:Evaluation Framework Design}

The \textbf{Sample-Specific Trigger Complexity} (SSTC) framework evaluates a fixed poison sample generation process \(F\) from pairs \((x_b,F(x_b))\).
Following Section~\ref{sec:Design Principles and Operationalization}, we train two convolutional networks to reconstruct \(x_b\) and to reproduce \(F(x_b)\) after adding a shared latent displacement.
The SSTC score records the number of residual blocks per network when the fit first meets the stopping criterion.

\paragraph{Basic block.}
Both networks use the residual convolutional block~\cite{he2016deep}
\begin{equation}
    B(x)=x+\operatorname{Conv}\!\left(\operatorname{ReLU}(x)\right).
    \label{eq:basic block}
\end{equation}
Each block preserves the tensor shape \(3\times32\times32\), which fixes the spatial resolution and channel width across evaluations.
The skip connection carries the input directly to the output, while the residual branch can learn a correction that varies with the input.
We apply spectral normalization to the convolutional weights~\cite{miyato2018spectral} to control the sensitivity of this branch during fitting.
If \(\kappa\) denotes the operator norm of the convolution's linear part, the \(1\)-Lipschitz property of ReLU and the triangle inequality give the block-level bound \(\operatorname{Lip}(B)\leq 1+\kappa\)~\cite{hager1979lipschitz}.

\begin{figure}[htbp]
    \centering
    \includegraphics[width=\linewidth]{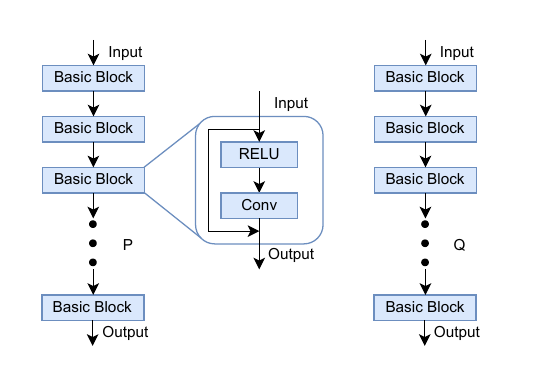}
    \caption{The encoder \(P\), decoder \(Q\), and residual block used by both networks.
    Each depth expansion adds one block to each network.}
    \label{fig:model pq}
\end{figure}

\paragraph{Networks \(P\), \(Q\), and shared displacement \(t_{\mathrm{fit}}\).}
Figure~\ref{fig:model pq} shows the two networks, each of which starts with one block.
The encoder \(P\) maps \(x_b\) to an image-shaped latent tensor.
The decoder \(Q\) processes either \(P(x_b)\) or \(P(x_b)+t_{\mathrm{fit}}\), using the same parameters in both branches.
We learn a single tensor \(t_{\mathrm{fit}}\in\mathbb{R}^{3\times32\times32}\) jointly with \(P\) and \(Q\) and share it across all inputs.
Its norm is unconstrained.

The shared tensor gives the networks a direct way to represent an input-independent displacement.
For example, if \(F(x)=x+c\), the choices \(P=Q=\operatorname{Id}\) and \(t_{\mathrm{fit}}=c\) satisfy both fitting targets.
For a general \(F\), the loss supervises the two observable outputs and leaves the allocation of the fit among \(P\), \(Q\), and \(t_{\mathrm{fit}}\) open.
The latent coordinates learned during fitting may therefore differ from those used in the existence proof of Supplementary Material~\ref{sec:Proof of Expressive Completeness}.

\paragraph{Training Data Pairs.}
We evaluate \(F\) as a black-box poison sample generation process with its parameters fixed throughout a run.
In the experiments, we sample an image from CIFAR-10 \(x\), draw Gaussian noise \(\xi\sim\mathcal{N}(0,\sigma^2 I)\), and use the noise-perturbed image as the benign samples \(x_b\).
Note that this CIFAR-10 dataset is not necessary requirement, one may also use other datasets with the same resolution, or generate random samples for training.
We then query \(F\) on that same sample to obtain \(x_p=F(x_b)\).
Resampling the noise across epochs exposes the networks to different inputs while preserving the correspondence within each pair.
Comparisons use the same sampling and preprocessing protocol because the fitted displacement is evaluated on the resulting input distribution.

\paragraph{Fitting loss.}
We minimize the weighted mean squared error over the sampled pairs:
\begin{equation}
\begin{aligned}
    \mathcal{L}
    ={}&(1-\lambda)\,
    \operatorname{MSE}\!\left(x_b, Q(P(x_b))\right)\\
    &+\lambda\,
    \operatorname{MSE}\!\left(
        x_p, Q(P(x_b)+t_{\mathrm{fit}})
    \right).
\end{aligned}
\end{equation}
The first term anchors the unshifted output to the benign samples.
The second term fits the output of the same decoder after the latent shift.
Together, the two targets constrain the predicted change
\(Q(P(x_b)+t_{\mathrm{fit}})-Q(P(x_b))\) to approximate \(F(x_b)-x_b\).
We use \(\lambda=0.6\) by default to give the shifted branch slightly greater weight.

\paragraph{Dynamic depth expansion.}
Let \(D_F\) denote the empirical mean perturbation energy of \(F\) on the benign sampless:
\begin{equation}
    D_F
    =\widehat{\mathbb{E}}_{x_b}
      \left[\operatorname{MSE}\!\left(F(x_b),x_b\right)\right].
\end{equation}
We set the initial loss threshold to \(\epsilon_0=0.01D_F\).
This choice ties the initial fitting tolerance to the scale of the observed perturbation.
For comparison, the identity predictor \(P=Q=\operatorname{Id}\) with \(t_{\mathrm{fit}}=0\) has zero reconstruction error and a joint loss of \(\lambda D_F\) on the same inputs.

Starting at depth \(d=1\), we train \(P\), \(Q\), and \(t_{\mathrm{fit}}\) with AdamW~\cite{loshchilov2017decoupled} and lightweight regularization.
If the monitored fitting loss reaches the current threshold, we stop and record \(d\).
If the loss plateaus above the threshold, we append one newly initialized block to each network, retain the previously learned parameters, reset the AdamW optimizer state, and multiply the threshold by \(1.1\).
Thus the threshold at depth \(d\) is
\begin{equation}
    \epsilon(d)=\epsilon_0\,1.1^{\,d-1}.
\end{equation}
Each expansion therefore gives the fit additional capacity and permits a larger residual error.
The threshold schedule forms part of the measurement protocol.

\paragraph{Sample-specificity index.}
Let \(\mathcal{C}\) denote the evaluation protocol, including the architecture, input sampling, optimization settings, plateau criterion, and threshold schedule.
For a run with random state \(\omega\), let \(d_k\) and \(\widehat{\mathcal{L}}_k\) denote the common network depth and monitored fitting loss at the \(k\)-th stopping check.
The reported score is
\begin{equation}
\begin{aligned}
    k_\ast
    &=\min\{k:\widehat{\mathcal{L}}_k\leq\epsilon(d_k)\},\\
    S_{\mathcal{C}}(F;\omega)
    &=d_{k_\ast}.
\end{aligned}
\end{equation}
The minimum selects the first successful check in the observed training run.
A score of \(1\) means that one block per network met the initial tolerance.
An input-dependent displacement can also receive this score if the one-block networks fit it sufficiently well.
Under a common protocol, a larger score means that the procedure underwent more depth expansions before meeting its stopping criterion.
This gives SSTC its interpretation as an ordinal measure of the capacity used to fit the observed input dependence.

\subsection{Perturbation-Normalized Fitting Threshold}
\label{sec:Perturbation-Normalized Fitting Threshold}
% During experiments, we find that certain requirement is necessary to ensure the fair comparison and preserving evaluation accuracy.
For each poison sample generation process \(F\), the initial threshold for evaluating this process should be proportionate with the average perturb on poison samples introduced by attaching the trigger. 
For example two poison sample generation process \(F_{a}\) and \(F_{b}\) are given to compare which one is more sample-specific, the \(MSE(x_{b}, F_{a}(x_{b}))/\epsilon_{a0}\) should share the same value with \(MSE(x_{b}, F_{b}(x_{b}))/\epsilon_{b0}\).

The reason is as follows: the above evaluation framework contains a shortcut. 
Specifically, for any given poison sample generation process \(F\), the models \(P\) and \(Q\) used to approximate the transformations \(T\) and \(IT\) can degenerate into identity-mappings, and the trigger \(t_{fit}\) can be set as an all-zero matrix. 
In this case, the benign samples reconstructed by \(P\) and \(Q\) are identical to its original, resulting in a loss of zero for this part. 
Meanwhile, the poison samples reconstructed by \(P\) and \(Q\) also become identical to the original benign samples, so the loss from the poison sample term merely reflects the perturbation introduced by adding the trigger \(t\). 
Since both the models \(P\) and \(Q\) as well as the trigger \(t_{fit}\) are initialized near zero, this shortcut is often found within a few epochs and subsequently serves as the base for followed training and optimization. 

When applying SSTC, it is necessary to normalize the relative optimization difficulty across different poison sample generation processes \(F\). 
Specifically, the initial threshold \(\epsilon_0\) should be defined as a \emph{fixed proportion} of the perturbation intensity introduced by the process \(F\), rather than as an absolute reconstruction error. 
This is because the optimization period from initialization to shortcut point of model \(P\) and \(Q\) does not reflect the intrinsic sample-specificity of the process \(F\). 
Only the subsequent reduction in reconstruction error corresponds to modeling the nonlinear, trigger-induced residuals. 
For instance, imagine a poison sample generation process \(F\) which has a perturbation intensity smaller than the threshold \(\epsilon_0\), then the fitting loss can meet the threshold in only a few epochs, no matter how sample-specific the \(F\) is.
Therefore, aligning the fitting threshold relative to perturbation strength ensures that the measured depth reflects comparable effective approximation effort, thereby guaranteeing fairness and comparability of SSTC scores.

Therefore in practice, we firstly measure the MSE loss caused by attaching the trigger via 
\begin{equation}
    MSE(x_{b}, F(x_{b})),
\end{equation}
then set a fixed percentage (1\%) of it as the initial loss threshold \(\epsilon_0\).

\section{Experimental Validation}
\label{sec:Experimental Validation}

\subsection{Environment Setup}
\label{sec:Environment Setup}
We evaluate SSTC on CIFAR-10, with images of resolution of [3, 32, 32], the pixel scale is also unified to range [0, 1].
We strongly recommend that, when using the SSTC framework to evaluate other backdoor attacks, the same image resolution and pixel-value scaling be adopted. Using different resolutions or pixel scales may lead to inconsistent measurement units, thereby undermining the comparability of results.

\subsection{Discriminative Capability of SSTC}
\label{sec:Discriminative Capability of SSTC}
We firstly verify the distinguishability of the SSTC evaluation framework.
During each epoch of the model \(P\) and \(Q\) training process, each sample in the dataset is superimposed with randomly generated gaussian noise, the resulting samples are regarded as benign samples \(x_{b}\), and corresponding poison samples are also generated accordingly.

We evaluate several representative backdoor attacks, which include: Badnets~\cite{gu2019badnets}, Bppattack~\cite{wang2022bppattack}, Wanet~\cite{nguyen2021wanet}, FIBA~\cite{feng2022fiba}, and 3S-attack~\cite{yin20253s}.
We also construct multiple classical poison sample generation processes to compare with.
The design details of these attacks and poison sample generation processes are in Supplementary Material~\ref{sec:Details of Each Poison Sample Generation Process}, and covered a wide category that with various trigger extraction methods and trigger embedding methods, therefore being qualified to demonstrate the distinguishability of SSTC evaluation framework.

\begin{table*}[htbp]
    \centering
    \begin{tabular}{l|ccc|ccc}
    \toprule
    Attack methods & \multicolumn{3}{c}{\textbf{Trigger intensity}} & SSTC score (Blocks) & Init Thres & Final loss \\
         & MSE & PSNR & SSIM & & & \\
    \midrule
    Badnets (3*3) & 0.002729 & 25.64 & 0.9778 &  4.93 & 0.000027 & 0.000040 \\
    Patch (15*15) & 0.002072 & 26.84 & 0.9766 &  1.13 & 0.000021 & 0.000017 \\
    Dithering     & 0.006734 & 21.72 & 0.9582 & 17.5 & 0.000067 & 0.000334 \\
    Bppattack     & 0.003557 & 24.49 & 0.8454 & 45 & 0.000036 & 0.002349 \\
    Wanet         & 0.006884 & 21.62 & 0.8460 & 48 & 0.000069 & 0.005967 \\
    DCT Replace   & 0.009516 & 20.22 & 0.8738 & 38 & 0.000095 & 0.003220 \\
    DCT Patch     & 0.006675 & 21.76 & 0.8962 &  1 & 0.000067 & 0.000064 \\
    3S-attack     & 0.002378 & 26.24 & 0.9573 & 39 & 0.000024 & 0.000867 \\
    FFT Replace   & 0.007616 & 21.18 & 0.7859 &  1 & 0.000076 & 0.000075 \\
    FFT Patch     & 0.007027 & 21.53 & 0.7808 &  1 & 0.000070 & 0.000070 \\
    FIBA          & 0.004269 & 23.70 & 0.9802 & 22 & 0.000043 & 0.000307 \\
    \bottomrule
    \end{tabular}
    \caption{The SSTC score of various backdoor attacks and poison sample generation processes.}
    \label{tab:SSTC_score_attacks}
\end{table*}

The evaluation results of the above attacks and poison sample generation processes are shown in Table~\ref{tab:SSTC_score_attacks}. 
The results are aligned with intuition, that spatial backdoor attacks such as Badnets~\cite{gu2019badnets} are fitted with less blocks (i.e. lower SSTC score), these attacks are previously regarded as \emph{sample-agnostic}.
While the spectral domain based and warping field based attacks such as Wanet, FIBA, and 3S-attack require much more blocks to meet the threshold on fitting loss (i.e. higher SSTC score), these attacks are typically regarded as \emph{sample-specific}.
These results provide an initial empirical validation to the discriminative capability that the SSTC evaluation framework is capable of distinguish between sample-agnostic backdoor attacks and sample-specific backdoor attacks.

\subsection{Sample-Specificity vs Learnability}
\label{sec:Sample-Specificity vs Learnability}
In this experiment, we investigate the trade-off between sample-specificity and learnability.
We tested the attack methods mentioned above and unified their perturbation intensity caused by the poison sample generation process, then investigate how the ASR of these attacks grow with the increase of the poisoning rate.
Then their growth rate is computed and are used to draw scatter plot with their SSTC score, to see the trend between sample-specificity and learnability.

For a specific poison sample generation process, the growth of ASR corresponds to the increase poisoning rate forms a shape of
\begin{equation}
    ASR=1-e^{-\alpha\cdot\rho}
    \label{eq:learnability}
\end{equation}
where the \(\alpha\) denotes the \emph{learnability} of that process and \(\rho\) being the poisoning rate.
The larger the computed \(\alpha\) is, the higher the learnability the attack possesses.
We choose to use this function to fit the curve between ASR and poisoning rate, because (1) when the poisoning rate is 0, the ASR is necessarily 0, (2) the maximum possible ASR is 100\%, and (3)when the poisoning rate increases, the ASR usually grows fast at first and gradually speed down.

Therefore, for each poison sample generation process, we measure its sample-specificity score via SSTC.
Then we set the number of poison sample to from 100 to 2000 (poisoning rates from 0.167\% to 3.33\%). 
Under each poisoning rate, the ASR of this poison sample generation process is collected.
So that we have a series of data pair of [poisoning rate, ASR], then this data is used to fit the function~\ref{eq:learnability} to compute the learnability \(\alpha\).
Note that the learnability feature of poison sample generation process is also highly abstract and dimensionless, so its specific score highly depends on the measurement.
For the results to be comparable, the measurement and computation method of learnability must be unified and consistent.

\begin{figure}
    \centering
    \includegraphics[width=1\linewidth]{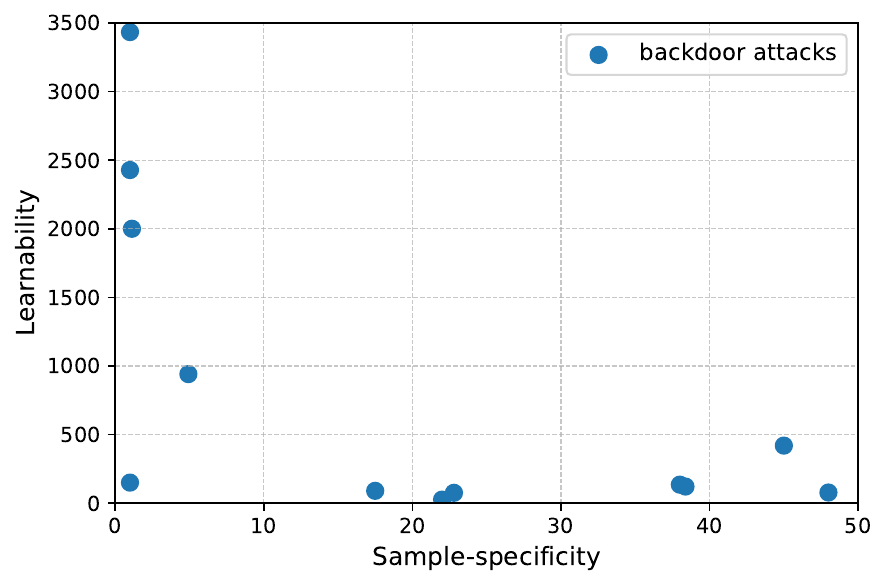}
    \caption{The x-y plot of sample-specificity and learnability of various backdoor attacks}
    \label{fig:sample_specificity_learnability_attacks}
\end{figure}

From the Figure~\ref{fig:sample_specificity_learnability_attacks}, it can be observed that different poison sample generation processes exhibit varying levels of sample-specificity and learnability. 
Overall, however, they display a relationship resembling an inverse function: as the sample-specificity of a poison sample generation process increases, its learnability generally decreases.
For most poison sample generation processes, the points formed by their sample-specificity and learnability lie close to this monotonic curve. 
Nevertheless, certain poison sample generation processes, due to more refined or well-optimized designs, yield points that lie above the curve, indicating relatively better learnability under comparable levels of sample-specificity. 
Conversely, some poorly designed poisoning methods produce points below the curve, reflecting lower learnability than would be expected at their level of sample-specificity.
Therefore, not all poison sample generation processes fall exactly on the monotonic function. 
Instead, they are distributed around it, occupying a region that includes the curve itself as well as areas slightly above and below it.

To more accurately characterize the relationship between sample-specificity and learnability, it is necessary to control for the variable of \emph{design sophistication} in the poison sample generation process. 
To this end, we conducted an additional experiment.
We first selected two representative poisoning methods: Patch and WaNet. 
The Patch-based attack exhibits very low sample-specificity, whereas WaNet demonstrates a high degree of sample-specificity. 
We then construct a new poison sample generation process by forming a weighted combination of these two methods, introducing a parameter \(\phi\) to control the interpolation weight:
\begin{equation}
    F_{con}=(1-\phi) \cdot F_{Patch} + \phi \cdot F_{WaNet},
    \label{eq:constructed poison sample generation process}
\end{equation}
where the \(F_{con}\) is the constructed poison sample generation process.
In this way, we generated a family of poison sample generation processes that vary continuously with respect to \(\phi\), where the level of sample-specificity can be systematically adjusted through this parameter.
The initial perturbation intensity of patch and Wanet are matched so that altering \(\phi\) will not change the overall perturbation intensity of the constructed poison sample generation process.
Because the constituent components of this family of poison sample generation processes remain fixed, the overall level of design sophistication is effectively controlled and does not vary substantially across different \(\phi\) values. 
For each fixed \(\phi\), we measured both the sample-specificity (via SSTC) and the learnability (via fitting Equation~\ref{eq:learnability}) of the resulting poison sample generation process, treating each configuration as a data point. 
By sweeping \(\phi\) across a range of values and repeating this measurement procedure, we obtained a series of paired observations of sample-specificity and learnability.

\begin{figure}
    \centering
    \includegraphics[width=1\linewidth]{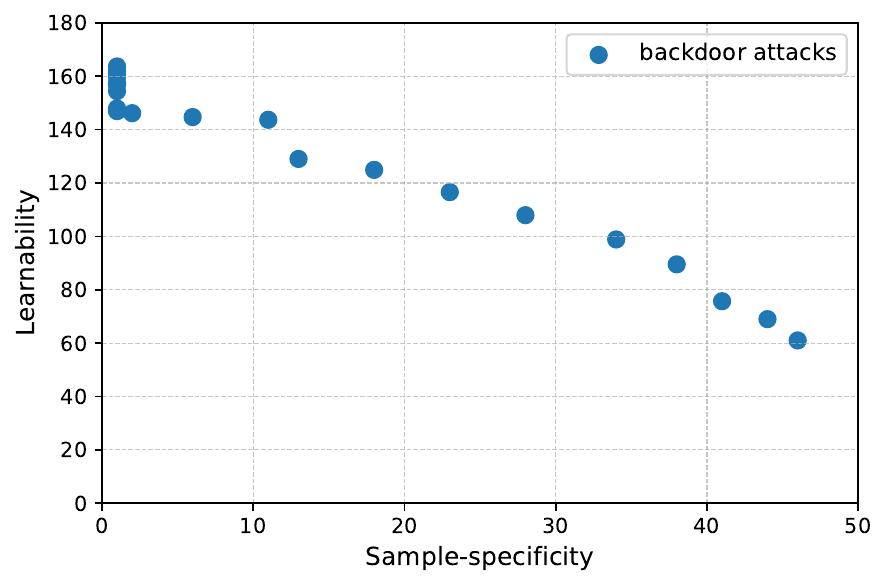}
    \caption{The relationship between sample-specificity and learnability on the constructed poison sample generation process series in which the design sophistication is controlled.}
    \label{fig:sample_specificity_learnability}
\end{figure}

The experimental results, as illustrated in the Figure~\ref{fig:sample_specificity_learnability}, showing that once design sophistication is controlled, sample-specificity and learnability exhibit a monotonic and smooth relationship. 
This empirical trend indicates a clear correlation and trade-off between the two quantities. 
Therefore, sample-specificity constitutes a significant intrinsic factor influencing the performance characteristics of backdoor attacks.

\subsection{Lower-bound Validation}
\label{sec:Lower-bound Validation}
A valid sample-specificity evaluation framework should have a zero point.
That is, when a poison sample generation process is with zero sample-specificity, the evaluation framework should produce a lowest score (in SSTC environment 1).
Therefore, we test the SSTC evaluation framework on a identity transform to see if the model \(P\) and \(Q\) can converge in only 1 block.

\begin{figure}[htbp]
    \centering
    \includegraphics[width=1\linewidth]{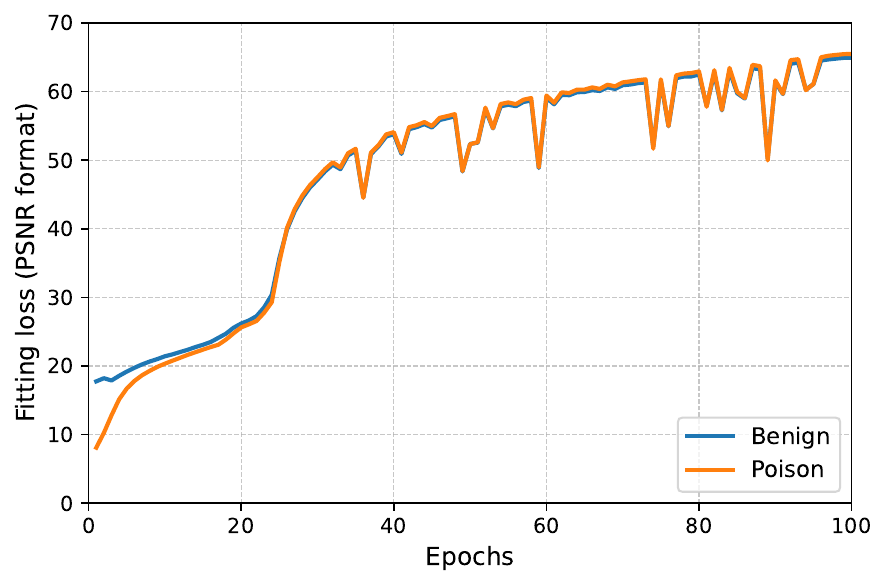}
    \caption{The change of the reconstruction error of benign samples and poison samples in PSNR format, when fitting the identical transform.}
    \label{fig:PSNR_identical}
\end{figure}

Specifically, in this experiment, we define the poison sample generation process as: do nothing and return the exact benign sample.
Then use the SSTC framework to fit it.
We find the results aligned with expectation, that the fitting loss drops continuously and reached a very high fitting accuracy in minutes.
Figure~\ref{fig:PSNR_identical} shows the detail of the increase of the fitting loss in the first 100 \textbf{epochs}, the reconstruction errors of both benign samples and poison samples are shown in PSNR format, which is essentially the log format of reconstruction error in MSE.
We choose to use PSNR rather than MSE to visualize the loss evolution during the fitting process because the MSE values span multiple orders of magnitude. 
Taking the logarithmic form of the error therefore provides a clearer and more informative view of the fine-grained variations in loss throughout optimization.
This results indicate that the SSTC evaluation framework can correctly recognize poison sample generation processes with zero sample-specificity, meaning that the SSTC has a solid lower bound.

\subsection{Fitting Invalid Mechanism}
\label{sec:Fitting Invalid Mechanism}
\begin{figure}[htbp]
    \centering
    \includegraphics[width=1\linewidth]{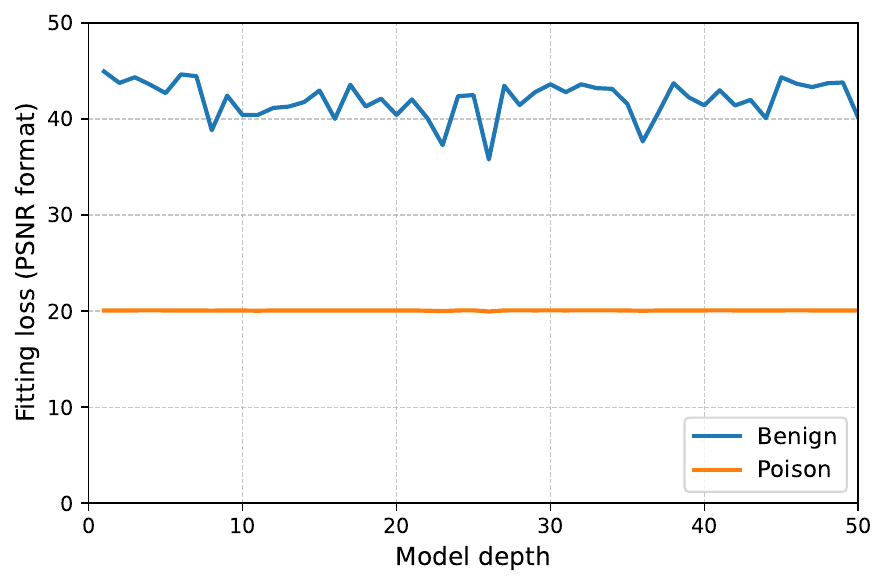}
    \caption{The evolution of reconstruction error (in PSNR) for benign samples and poison samples when fitting a pure-noise trigger.}
    \label{fig:PSNR_noise}
\end{figure}

As discussed in Section~\ref{sec:Requirements on Valid Backdoor Attacks}, a valid poison sample generation process must follow a clear and deterministic rule. 
In particular, the trigger should encode a consistent artificial mechanism that can be learned by the model through gradient accumulation across poison samples. 
Pure noise violates this requirement: although it introduces perturbations, it carries no reusable structure and therefore contributes no learnable signal while only increasing optimization difficulty.
Figure~\ref{fig:PSNR_noise} illustrates the evolution of the SSTC fitting loss under this setting, and the observed behavior is fully consistent with this expectation: the loss remains trapped at the shortcut level throughout the entire optimization process.

Before conducting this experiment, the intensity of the noise trigger was calibrated to correspond to a PSNR of exactly 20~dB relative to the original benign sample.
This design choice leads to a particularly informative observation.
As shown in Figure~\ref{fig:PSNR_noise}, the PSNR reconstruction error of poison samples remains consistently at 20~dB and does not change as the depth of models \(P\) and \(Q\) increases.
In contrast, the reconstruction error of benign samples fluctuates around 40~dB, indicating substantially higher reconstruction fidelity.

This behavior corresponds exactly to the theoretical shortcut solution of the SSTC framework.
Specifically, the models \(P\) and \(Q\) degenerate into identical identity mappings, while the learnable trigger \(t\) collapses to an all-zero matrix.
Under this degenerate solution, benign samples are reconstructed almost perfectly, whereas poison samples incur a reconstruction error that directly reflects the fixed noise perturbation introduced during poison data generation.
This explains the persistent and invariant PSNR gap observed throughout the optimization process.
Theoretical explanation to why noise cannot be learned is in Supplementary Material~\ref{sec:Understanding the Experiment Results of Fitting Invalid Mechanism}.

These results confirm that when the poison sample generation process is based on unstructured noise, the SSTC optimization converges to the theoretical shortcut solution and refuses to attribute any representational complexity to the trigger.
This demonstrates that pure noise does not constitute a learnable backdoor mechanism, as no latent domain exists in which noise-induced gradients can be aligned across samples.
More importantly, it provides empirical support for interpreting sample-specificity as the difficulty of identifying the trigger’s latent representation, shows that this difficulty is unbounded for noise-based poison sample generation processes, and validates that SSTC behaves conservatively and consistently with theory by not assigning spurious complexity scores to fundamentally unlearnable poisoning mechanisms.

\subsection{Experiments on Badnets and Discoveries}
\label{sec:Experiments on Badnets and Discoveries}
We tested the Badnets~\cite{gu2019badnets} with SSTC and have the following interesting results.
In the experiment setting, we set the trigger to fixed-size square, the pixels with in the trigger are set to 1 (pixel value range is from 0 to 1) through out the entire experiments when attached with the trigger.
Then we vary the trigger size, and check under each trigger size, what sample-specificity score might the SSTC evaluation framework come up with, i.e. how many blocks might the model \(P\) and \(Q\) require for fitting.

\begin{figure}[htbp]
    \centering
    \includegraphics[width=1\linewidth]{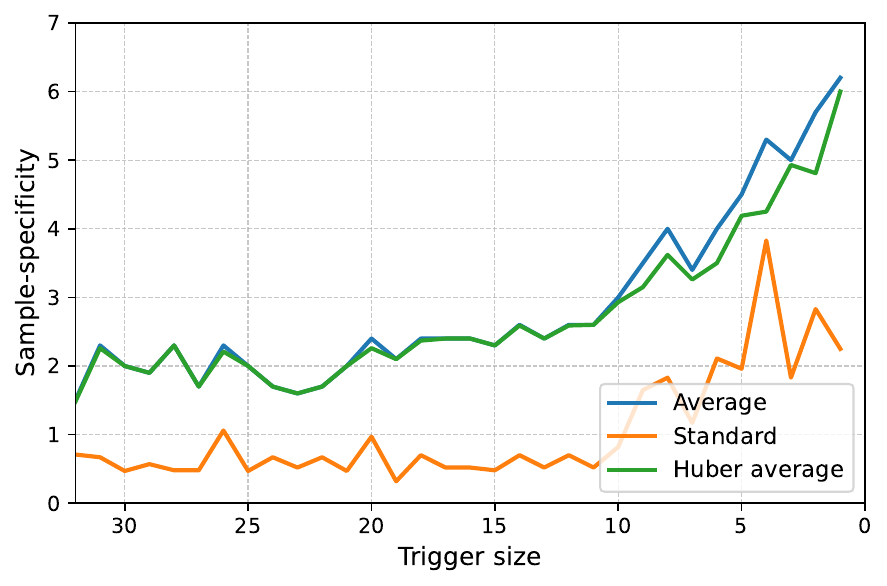}
    \caption{The sample-specificity score of Badnets under various trigger size, in format of average, standard deviation, and Huber average.}
    \label{fig:SSTC_score_badnets}
\end{figure}

Figure~\ref{fig:SSTC_score_badnets} shows the resulting SSTC score of Badnets under various trigger size.
Preliminary experiments on Badnets~\cite{gu2019badnets} discovered that the fitting results under multiple independent run are different in various scales.
Therefore only run SSTC on a poison sample generation process for one time may leads to imprecise result. 
Therefore, for each trigger size shown in Figure~\ref{fig:SSTC_score_badnets}, we had 10 independent runs, and computed the average, standard deviation, and Huber average of that 10 runs.
From the Figure~\ref{fig:SSTC_score_badnets} we can tell that with the increase of the trigger size, the sample-specificity of the Badnets decrease, and the results across different runs become more consistent.
This leads to a new observation on BadNets: the trigger size has a direct impact on sample-specificity, smaller trigger sizes tend to induce higher sample-specificity. 
While explanation to this phenomenon is in Supplementary Material~\ref{sec:Understanding the Experiment Results of Evaluating Badnets}, this suggests that BadNets does not correspond to a single fixed sample-specificity level, but rather represents a family of poison sample generation processes with varying degrees of sample-specificity. 
And the SSTC evaluation framework is able to distinguish among these variants despite them sharing the same attack name. 

Another observation is that certain poison sample generation processes yield stable SSTC scores across multiple runs (low standard deviation score), while others exhibit significant variability(high standard deviation score), producing a wide range of scores. 
This indicates the presence of a \emph{multi-solution area} in the optimization landscape. 
Consequently, we recommend running SSTC multiple times when evaluating a given process and propose using the Iteratively Reweighted Least Squares~\cite{holland1977robust} (IRLS) (in this experiment, we selected the Huber average) algorithm to estimate a robust center value as the final sample-specificity score. 

\begin{figure}[htbp]
    \centering
    \includegraphics[width=1\linewidth]{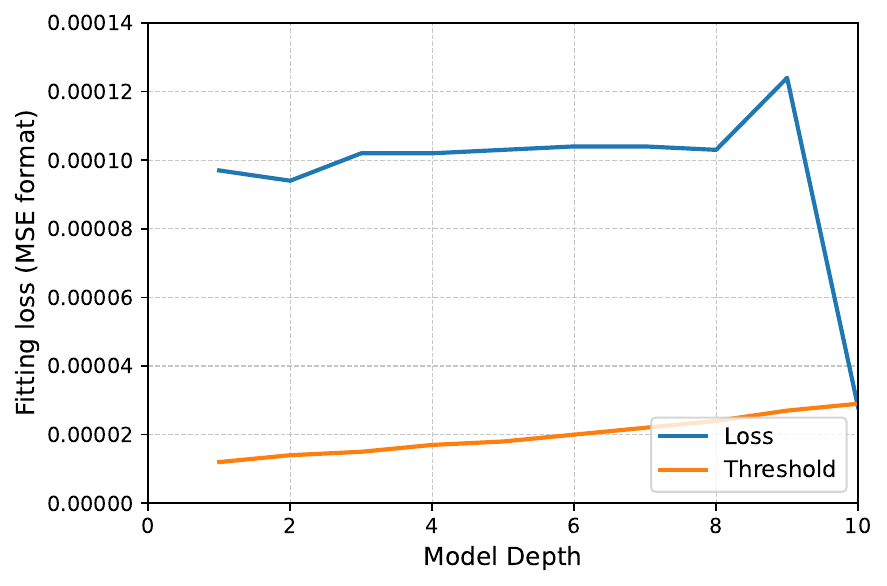}
    \caption{Basin effect demonstrated in SSTC fitting process, the reached fitting loss and corresponding threshold in each model depth.}
    \label{fig:basin_effect}
\end{figure}

Besides, we have also identified a \emph{basin effect} in the fitting process. 
Figure~\ref{fig:basin_effect} demonstrates a representative example, where the fitting loss does not decrease smoothly as the depth of models~\(P\) and~\(Q\) increases. 
Instead, the loss often remains nearly constant over a range of depths and then drops sharply once a critical depth is reached. 
This behavior can be interpreted as a basin effect, where model fitting accuracy does not improve linearly with representational capacity, but instead improves abruptly once the model becomes sufficiently expressive to capture the underlying transform.
Theoretical explanation to how instability and basin effect occurred can be found in Supplementary Material~\ref{sec:Understanding the Instability and Basin Effect}.

\subsection{Sample-Specificity vs Perturbation Intensity}
\label{sec:Sample-Specificity vs Perturbation Intensity}
In this part of the experiment, we aim to verify that perturbation intensity introduced by a poison sample generation process does not influence its sample-specificity.

It is important to clarify that not every parameter commonly assumed to be independent of sample-specificity is truly neutral with respect to it. 
Some parameters may appear to control only perturbation magnitude, yet in fact alter the structural behavior of the poison sample generation process.
For example, in BadNets~\cite{gu2019badnets}, one might initially assume that varying the trigger size does not affect sample-specificity. 
However, previous experimental results demonstrate that this assumption is incorrect. 
Likewise, the pixel value assigned to the trigger region can also influence the sample-specificity of BadNets.

Therefore, when validating that perturbation intensity does not affect sample-specificity, it is essential to vary only parameters that scale perturbation magnitude while preserving the underlying mechanism of the poison sample generation process. 
Any parameter that modifies include but not limit to branching behavior, clipping effects, or nonlinear structure cannot be treated as a pure perturbation intensity control. 
Otherwise, the experiment would confound perturbation strength with structural changes in the poison sample generation process.
To conduct a valid verification, we require a poisoning mechanism whose structural form remains fixed while perturbation magnitude can vary.

From the results shown in Table~\ref{tab:SSTC_score_attacks}, we observe that DCT Patch requires only one block to fit, indicating that this poison sample generation process is nearly completely sample-agnostic. 
Therefore, we perform this part of the experiment under the DCT Patch setting instead of Badnets. 
Various trigger appearances and perturbation intensities are tested to examine whether the sample-specificity score changes under pure intensity scaling.

\begin{table}[htbp]
    \centering
    \begin{tabular}{ccc|ccc}
    \toprule
    \multicolumn{3}{c}{Perturbation Intensity} & Blocks & Threshold & loss \\
    MSE & PSNR & SSIM &  &  & \\
    \midrule
    0.000107 & 39.69 & 0.9965 & 1 & 0.000001 & 0.000001 \\
    0.000427 & 33.70 & 0.9897 & 1 & 0.000004 & 0.000004 \\
    0.000959 & 30.18 & 0.9761 & 1 & 0.000010 & 0.000008 \\
    0.001687 & 27.73 & 0.9642 & 1 & 0.000017 & 0.000014 \\
    0.002629 & 25.80 & 0.9471 & 1 & 0.000026 & 0.000023 \\
    0.003763 & 24.25 & 0.9302 & 1 & 0.000038 & 0.000023 \\
    0.005116 & 22.91 & 0.9116 & 1 & 0.000051 & 0.000051 \\
    0.006625 & 21.79 & 0.8947 & 1 & 0.000066 & 0.000056 \\
    0.008390 & 20.76 & 0.8626 & 1 & 0.000084 & 0.000081 \\
    0.010176 & 19.92 & 0.8396 & 1 & 0.000102 & 0.000096 \\
    \bottomrule
    \end{tabular}
    \caption{The SSTC score of \emph{DCT Patch} process under various perturbation intensity setting.}
    \label{tab:perturbation intensity}
\end{table}

Table~\ref{tab:perturbation intensity} demonstrates the SSTC score of \emph{DCT Patch} process under various perturbation intensity setting.
It is clear that the sample-specificity is indeed independent to perturbation intensity introduced by the trigger, as the measured SSTC scores under various perturbation intensity remain the same.

\begin{table}[htbp]
    \centering
    \begin{tabular}{c|ccc|ccc}
    \toprule
    Runs & \multicolumn{3}{c}{Perturbation Intensity} & Blocks & Threshold & loss \\
    & MSE & PSNR & SSIM &  &  & \\
    \midrule
    1 & 0.006675 & 21.76 & 0.8962 & 1 & 0.000067 & 0.000064 \\
    2 & 0.006610 & 21.80 & 0.8966 & 1 & 0.000066 & 0.000066 \\
    3 & 0.006630 & 21.78 & 0.8816 & 1 & 0.000066 & 0.000065 \\
    4 & 0.006663 & 21.76 & 0.8924 & 1 & 0.000067 & 0.000066 \\
    5 & 0.006656 & 21.77 & 0.8923 & 1 & 0.000067 & 0.000065 \\
    6 & 0.006601 & 21.80 & 0.8883 & 1 & 0.000066 & 0.000062 \\
    7 & 0.006583 & 21.82 & 0.8905 & 1 & 0.000066 & 0.000065 \\
    8 & 0.006657 & 21.77 & 0.8882 & 1 & 0.000067 & 0.000063 \\
    9 & 0.006708 & 21.73 & 0.8998 & 1 & 0.000067 & 0.000066 \\
    10 & 0.006562 & 21.83 & 0.8906 & 1 & 0.000066 & 0.000059 \\
    \bottomrule
    \end{tabular}
    \caption{The SSTC score of \emph{DCT Patch} process under various trigger appearance.}
    \label{tab:trigger appearance}
\end{table}

On the other hand, we also tested if the trigger appearance may affect sample-specificity.
To verify this, we randomly generated multiple spectral triggers that can cause the same scale of perturbation intensity.
Then, each generated trigger is tested the SSTC score.
The results are shown in Table~\ref{tab:trigger appearance}, from which we can tell that the trigger appearance is indeed independent to sample-specificity.
The two results jointly prove that: Sample-specificity can only come from the complexity of nonlinear parts of transform \(T\) and \(IT\), while the complexity of the trigger has no contribution to sample-specificity.

The results verify that perturbation intensity has no influence on the sample specificity, therefore validate that although the Badnets trigger size experiments performed in Section~\ref{sec:Experiments on Badnets and Discoveries} did not control the perturbation, the results and conclusions are not affected.
Rather, it is improper to try unify the perturbation intensity under different trigger size because there is no pure perturbation intensity control in Badnets.
Instead, setting the trigger intensity to a unified upper or lower bound introduces minimal mechanism change to the Badnets, therefore preserve the sample-specificity of it.

\section{Discussion}
\label{sec:Discussion}

\subsection{Interpretation of SSTC Score}
\label{sec:Interpretation of SSTC Score}
The SSTC score is not an absolute quantity but a \emph{relative} metric, whose purpose is to reflect the relative ordering of sample-specificity across different attacks or poison sample generation processes. 
For instance, if attack~A achieves an SSTC score of~5 while attack~B achieves a score of~10, this does not imply that~B is twice as sample-specific as~A. Rather, it only indicates that~B exhibits a higher degree of sample-specificity than~A under the SSTC criterion. 

Because the notion of sample-specificity is defined as the extent to which the concrete appearance of poison samples and their triggers varies with the underlying benign inputs, this definition is inherently broad and dimensionless. 
As a result, different possible measurement approaches may yield numerical values that differ to varying degrees. 
Consequently, there is currently no absolute or canonical scale on which quantitative, computation-ready sample-specificity values can be defined. 
In existing literature and community practice, sample-specificity is therefore described almost exclusively in a \emph{qualitative} manner, typically classifying an attack or a poison sample generation process as either sample-specific or sample-agnostic.

The contribution of this work is to elevate the evaluation of this property to an \emph{ordinal} level. 
That is, we are able to rank different attack methods and compare which ones exhibit higher sample-specificity. 
But note, this work does not promote the measurement of sample-specificity to a fully \emph{quantitative} level. 
In particular, the sample-specificity values produced by SSTC are not intended to support arithmetic operations, and thus cannot be used to draw conclusions such as one attack being a certain multiple more sample-specific than another.

\subsection{SSTC Impact on Explainability}
\label{sec:SSTC Impact on Explainability}
Beyond providing an additional evaluation metric, SSTC also contributes to the explainability of backdoor attacks from a mechanism-level perspective. 
Existing evaluation paradigms mainly describe the external behavior of an attack through attack success rate, poisoning rate, and perturbation intensity. 
Although these metrics are useful for measuring empirical performance, they provide limited explanation of why different attacks exhibit different levels of learnability, stealthiness, and defense resistance. 
In particular, two attacks with similar perturbation intensity and poisoning rate may achieve different ASR and defense resistance, under same model structure and training setup. 
This phenomenon cannot be explained with the conventional matrix of perturbation intensity, poisoning rate and ASR, therefore require a structural indicator of sample-specificity.
SSTC addresses this limitation by interpreting a backdoor attack through the structure of its poison sample generation process. 
As a result, SSTC explains sample-specificity not as a superficial property of trigger appearance, but as an intrinsic property of the nonlinear structure that cannot be eliminated through linear reparameterization.

The interpretability provided by SSTC is different from conventional post-hoc model explanation methods. 
It does not aim to explain the prediction of a particular backdoored model on a particular input, nor does it identify individual neurons or features responsible for backdoor activation. 
Instead, it explains the poisoning mechanism before or independently of the victim model training process. 
In this sense, SSTC offers a mechanism-level interpretation of backdoor attacks: 
it characterizes what kind of artificial rule is injected into the training data, how this rule is represented across poison samples, and how much nonlinear structure is required to express it as a universal latent-domain trigger.

This mechanism-level interpretation also clarifies why attack names alone are insufficient for rigorous analysis. 
The same named attack may correspond to different poison sample generation processes under different parameter settings, and these processes may have different levels of sample-specificity. 
Conversely, visually different triggers may share the same structural sample-specificity if their differences are caused only by trigger appearance or perturbation intensity rather than by changes in nonlinear input dependence. 
SSTC therefore enables a more fine-grained interpretation of backdoor attacks by shifting the analysis from attack categories to the underlying poison sample generation mechanisms.

Overall, SSTC contributes to AI security interpretability by making the hidden structural complexity of poison sample generation process explicit and measurable. 
It provides an explanatory bridge between the design of poison sample generation processes and the observed empirical behavior of backdoor attacks. 
By doing so, it complements conventional performance-oriented metrics and supports more principled, transparent, and structurally grounded comparison of backdoor attacks.

\section{Related Works}
\label{sec:Related Works}

Backdoor attacks are traditionally evaluated by three primary metrics: 
benign accuracy (BA), attack success rate (ASR), and poisoning cost (e.g., poisoning rate or number of poison samples). 
This evaluation protocol was largely established in early works such as BadNets~\cite{gu2019badnets} and subsequent studies~\cite{ji2017backdoor, chen2017targeted, liu2018trojaning}, and remains the dominant benchmark in the literature.

As attack designs evolved, evaluation criteria expanded to include stealth-related factors, such as imperceptibility~\cite{zeng2023narcissus, huynh2024combat}, resistance to detection or purification~\cite{wang2019neural, doan2020februus}, and robustness under data augmentation or architectural transfer~\cite{qiu2021deepsweep, yuan2023you}. 
Invisible or input-aware triggers~\cite{li2021invisible, nguyen2021wanet} further motivated assessments of distribution consistency and cross-sample heterogeneity. 
More recent works on data-free and weight-level attacks~\cite{lv2023data, li2024badedit, cao2024data} extended evaluation beyond data poisoning scenarios.

\paragraph{Observation} Despite these developments, existing evaluation protocols remain centered on attack effectiveness and stealth under fixed perturbation budgets. 
They do not explicitly quantify the structural complexity of the poison sample generation process itself. 
In particular, the degree to which a trigger behaves in a sample-specific manner has not been formalized as an independent evaluation dimension.

To our knowledge, no prior work has formally and systematically investigated the sample-specificity feature in backdoor attacks, including proposing unified representation, identify the source of sample-specificity, and develop evaluation framework to measure it.
Our work complements existing metrics by introducing sample-specificity as a principled and structurally grounded axis of evaluation. 
Rather than focusing solely on ASR, perturbation magnitude, or defense resistance, we measure the intrinsic nonlinear complexity of the poison sample generation process, enabling ordinal comparison across both sample-agnostic and sample-specific backdoor attack methods.

\section{Conclusion}
\label{sec:Conclusion}
This paper introduces Sample-Specific Trigger Complexity (SSTC), a principled framework for evaluating the sample-specificity of backdoor triggers. 
SSTC measures how strongly trigger manifestation depends on individual inputs, addressing a key source of bias in existing backdoor evaluations.
We show that sample-specificity originates solely from nonlinear components of the poison sample generation process, while linear transforms can be absorbed into the trigger and do not contribute to this property. 
Based on this insight, we propose a dual-model optimization framework that isolates nonlinear complexity, using the minimal network depth required for fitting as an ordinal measure of sample-specificity.
Experiments across diverse backdoor attacks demonstrate the distinguishability and robustness of SSTC evaluation framework.
Furthermore, we also verified the correctness of the theory and made plenty of new discoveries.
Overall, SSTC provides a compact, theoretically grounded evaluation axis that complements existing metrics and clarifies the trade-off between sample-specificity and learnability in backdoor attacks.

\bibliography{reference}
\bibliographystyle{IEEEtran}

\newpage
\onecolumn

\section{Supplementary Material}
\label{sec:Supplementary Material}

\subsection{Data Availability Declaration}
\label{sec:Data Availability Declaration}
The anonymized source code and reproduction instructions are available at:
\url{https://anonymous.4open.science/r/Sample_Specificity_Trigger_Complexity_Evaluation_Framework-3054/}.

\subsection{Proof of Expressive Completeness}
\label{sec:Proof of Expressive Completeness}

We prove the expressive completeness claim in Section~\ref{sec:Universal Poison Sample Generation Process}.
For a given input domain \(\mathcal{X}\subseteq\mathbb{R}^{n}\), we fix the augmented state space \(\mathcal{H}\), the latent space \(\mathcal{Z}\), the embedding \(E\), the projection \(\pi\), and the trigger \(t_0\) independently of the process \(F\).
We then show that every deterministic map \(F:\mathcal{X}\to\mathcal{X}\) admits a bijection \(T_F:\mathcal{H}\to\mathcal{Z}\) satisfying
\begin{equation}
    F(x)
    = \pi\!\left(T_F^{-1}\!\left(T_F(E(x))+t_0\right)\right)
    \qquad \text{for all } x\in\mathcal{X}.
\end{equation}

\paragraph{Fixed spaces and maps.}
Choose
\begin{equation}
    \mathcal{H}=\mathcal{Z}
    =\mathbb{R}^{n}\times\mathbb{R}^{n}\times\mathbb{R},
\end{equation}
and write each state as \((u,v,a)\).
The first coordinate holds the observable output, the second retains a copy of the input, and the scalar coordinate records the fixed latent shift.
Define
\begin{equation}
    E(x)=(x,x,0), \qquad
    \pi(u,v,a)=u, \qquad
    t_0=(\mathbf{0},\mathbf{0},1),
\end{equation}
where \(\mathbf{0}\) denotes the zero vector in \(\mathbb{R}^{n}\).
Both \(E\) and \(\pi\) are linear, and \(\pi(E(x))=x\).

\paragraph{Construction of the inverse pair.}
Fix any deterministic map \(F:\mathcal{X}\to\mathcal{X}\).
To define the transform on the entire augmented space, extend the displacement \(F(v)-v\) to a map \(d_F:\mathbb{R}^{n}\to\mathbb{R}^{n}\) by setting
\begin{equation}
    d_F(v)=
    \begin{cases}
        F(v)-v,     & v\in\mathcal{X},\\
        \mathbf{0}, & v\notin\mathcal{X}.
    \end{cases}
\end{equation}
Define the forward and inverse transforms by
\begin{equation}
    \begin{aligned}
        T_F(u,v,a)  &= \bigl(u-a\,d_F(v),\,v,\,a\bigr),\\
        IT_F(u,v,a) &= \bigl(u+a\,d_F(v),\,v,\,a\bigr).
    \end{aligned}
\end{equation}
Both maps preserve \(v\) and \(a\), so each composition adds and subtracts exactly the same vector \(a\,d_F(v)\).
Hence
\begin{equation}
    IT_F\circ T_F=\operatorname{Id}_{\mathcal{H}},
    \qquad
    T_F\circ IT_F=\operatorname{Id}_{\mathcal{Z}}.
\end{equation}
Thus \(T_F\) is a bijection with \(IT_F=T_F^{-1}\), including when \(F\) is many-to-one.

\paragraph{Recovery of the prescribed output.}
For every \(x\in\mathcal{X}\), the scalar coordinate of \(E(x)\) is zero, so \(T_F(E(x))=(x,x,0)\).
Adding \(t_0\) changes this state to \((x,x,1)\).
Applying \(IT_F\) gives
\begin{equation}
    \begin{aligned}
        IT_F\!\left(T_F(E(x))+t_0\right)
        &= \bigl(x+d_F(x),\,x,\,1\bigr)\\
        &= \bigl(F(x),\,x,\,1\bigr).
    \end{aligned}
\end{equation}
Projection onto the first coordinate therefore yields
\begin{equation}
    \pi\!\left(IT_F\!\left(T_F(E(x))+t_0\right)\right)
    = F(x),
\end{equation}
as required by Equation~\eqref{eq:poi sam gen pro}.
If two distinct inputs have the same output under \(F\), their augmented states remain distinguishable through the second coordinate until \(\pi\) selects the first coordinate.
The construction therefore represents non-injective processes while preserving exact two-sided invertibility on the augmented space.

\subsection{Reordering the Modules of a Reversible Transform}
\label{sec:Theorems and Proofs of Decomposition}

Supplementary Material~\ref{sec:Proof of Expressive Completeness} establishes that every deterministic process \(F\) admits a representation on an augmented state space.
Here we prove the factorization used in Section~\ref{sec:Decomposition of the Poison Sample Generation Process} when the internal transform \(T:\mathcal{H}\to\mathcal{Z}\) is given as a finite composition of individually invertible modules.
We express the modules in common vector-space coordinates so that linear changes of coordinates and their conjugations are well defined.
The embedding \(E\) and projection \(\pi\) remain outside the factorization throughout.

\begin{theorem}[Collection of the linear modules]
Let \(T=A_k\circ\cdots\circ A_1\), where each \(A_i\) is an invertible linear or nonlinear module.
Then \(T\) admits a factorization
\[
    T=L\circ N,
\]
where \(L\) is the composition of the original linear modules in their original relative order, and \(N\) is a composition of the original nonlinear modules after invertible linear changes of coordinates.
An empty composition denotes the identity.
\end{theorem}

\begin{proof}
Consider an adjacent pair \(M\circ A\), where \(M\) is nonlinear and \(A\) is linear.
Define \(\widetilde M=A^{-1}\circ M\circ A\).
Then
\[
    A\circ\widetilde M
    =A\circ(A^{-1}\circ M\circ A)
    =M\circ A.
\]
This identity moves \(A\) one position to the left in the written composition, toward the latent output of \(T\).
The conjugated module \(\widetilde M\) is invertible.
It is also nonlinear, since linearity of \(\widetilde M\) would imply linearity of \(M=A\circ\widetilde M\circ A^{-1}\).

To see that the procedure terminates, count the pairs in the written composition for which a nonlinear module lies to the left of a linear module.
Each adjacent swap decreases this count by one and preserves the relative order among the linear modules.
After finitely many swaps, the count is zero.
All linear modules then precede all nonlinear modules in the written composition, giving \(T=L\circ N\) as claimed.
Individual factors in \(N\) are nonlinear, but their composition can still be affine or even the identity.
\end{proof}

\begin{theorem}[Preservation of the inverse pair at every swap]
Let \(IT=T^{-1}=A_1^{-1}\circ\cdots\circ A_k^{-1}\).
At each forward swap \(M\circ A=A\circ\widetilde M\), replace the corresponding inverse segment \(A^{-1}\circ M^{-1}\) by \(\widetilde M^{-1}\circ A^{-1}\).
After every such swap, the resulting maps \(T'\) and \(IT'\) satisfy
\[
    IT'\circ T'=\operatorname{Id}_{\mathcal H},
    \qquad
    T'\circ IT'=\operatorname{Id}_{\mathcal Z}.
\]
In particular, the final factorization \(T=L\circ N\) has inverse \(IT=N^{-1}\circ L^{-1}\).
\end{theorem}

\begin{proof}
Write the complete transform around one adjacent pair as
\[
    T=R\circ M\circ A\circ S,
    \qquad
    IT=S^{-1}\circ A^{-1}\circ M^{-1}\circ R^{-1},
\]
where \(S\) and \(R\) collect the modules applied before and after the pair, respectively.
The first theorem gives the reordered forward segment
\(B=A\circ\widetilde M=M\circ A\).
Since \(\widetilde M^{-1}=A^{-1}\circ M^{-1}\circ A\), the reordered inverse segment satisfies
\[
    B^{-1}
    =\widetilde M^{-1}\circ A^{-1}
    =A^{-1}\circ M^{-1}.
\]
Thus the new forward and inverse segments each compute the same map as the segment they replace.

Substituting these segments into the full compositions gives
\(T'=R\circ B\circ S\) and \(IT'=S^{-1}\circ B^{-1}\circ R^{-1}\).
Writing juxtaposition for composition, we can now verify cancellation in both directions:
\[
\begin{aligned}
    T'IT'
    &=R B(SS^{-1})B^{-1}R^{-1}\\
    &=R(BB^{-1})R^{-1}\\
    &=\operatorname{Id}_{\mathcal Z},\\[3pt]
    IT'T'
    &=S^{-1}B^{-1}(R^{-1}R)B S\\
    &=S^{-1}(B^{-1}B)S\\
    &=\operatorname{Id}_{\mathcal H}.
\end{aligned}
\]
This calculation applies at every adjacent swap, including when \(R\) or \(S\) is the identity.
Induction over the finite sequence of swaps proves the claim.
\end{proof}

\paragraph{Absorption of the outer linear factor.}
Substituting \(T=L\circ N\) and \(IT=N^{-1}\circ L^{-1}\) into Equation~\eqref{eq:poi sam gen pro} yields
\begin{equation}
\begin{aligned}
    F(x)
    &=\pi\!\left(
        N^{-1}\!\left(L^{-1}\!\left(L(N(E(x)))+t\right)\right)
      \right)\\
    &=\pi\!\left(
        N^{-1}\!\left(N(E(x))+L^{-1}t\right)
      \right).
\end{aligned}
\end{equation}
The second equality follows from the linearity of \(L^{-1}\).
Hence \(t'=L^{-1}t\) remains fixed across inputs, and the pair \((N,t')\) induces the same observed process as \((T,t)\).
This proves Equation~\eqref{eq:linear&nonlinear} while retaining both \(E\) and \(\pi\).

\paragraph{Relation between factorizations.}
For a fixed initial module sequence, the collection procedure preserves the relative order of the linear modules.
Their product \(L\) is therefore fixed, and so is the residual map \(N=L^{-1}\circ T\), regardless of the order in which eligible swaps are performed.
More generally, suppose that the same \(T\) is given by two factorizations \(T=L_1\circ N_1=L_2\circ N_2\), with \(L_1\) and \(L_2\) invertible and linear.
Set \(K=L_2^{-1}\circ L_1\) and \(t_i=L_i^{-1}t\).
Then
\[
    N_2=K\circ N_1,
    \qquad
    N_2^{-1}=N_1^{-1}\circ K^{-1},
    \qquad
    t_2=K t_1.
\]
These identities give the simultaneous change of latent coordinates described in Section~\ref{sec:Universal Poison Sample Generation Process}.
They preserve \(F(x)\), and hence the observed perturbation \(F(x)-x\), for every input.

\subsection{Details of Each Poison Sample Generation Process}
\label{sec:Details of Each Poison Sample Generation Process}
In Section~\ref{sec:Discriminative Capability of SSTC}, we selected a multiple backdoor attacks and poison sample generation processes to test the discriminative ability of the SSTC evaluation framework.
Here we demonstrate the details of each attack and poison sample generation process as follow:

\paragraph{Badnets}
The idea of Badnets~\cite{gu2019badnets} is replacing the pixels in a certain area with an attacker designated value. 

\paragraph{Patching based attack}
This attack works similarly with Badnets~\cite{gu2019badnets}, but instead of replacing the pixel values in trigger area, this attack add a certain pixel value on top of the original pixel value in the trigger area.

\paragraph{Dithering}
In this poison sample generation process, the pixel value is attached to its surrounding pixels with a certain weight.
This poison sample generation process is inspired by~\cite{wang2022bppattack}.

\paragraph{Bppattack}
The Bppattack~\cite{wang2022bppattack} utilizes image quantization and dithering to generate poison samples. 
First, the color bits of each pixels are reduced.
Then the error introduced in this process is attached to this pixel and the surrounding pixels.

\paragraph{Wanet}
The Wanet~\cite{nguyen2021wanet} firstly generate a warping field as the trigger, then by deploying it on benign samples to generate poison samples.

\paragraph{DCT replacement based attack}
This kind of attack firstly transform a sample to frequency domain via DCT~\cite{khayam2003discrete}, then replace the amplitudes of certain frequencies to the attacker designated values. 
The idea is similar to Badnets~\cite{gu2019badnets} but only operate in frequency domain.

\paragraph{DCT patching based attack}
Similarly, this poison sample generation process also transform a sample to frequency domain via DCT~\cite{khayam2003discrete}.
But instead of replacing the amplitude values, this process add a certain amount to the amplitudes whose corresponding frequencies are in the trigger area.

\paragraph{3S-attack}
The 3S-attack~\cite{yin20253s} firstly generate a spectral trigger utilizing the original dataset, a preliminary model, and Grad-CAM~\cite{selvaraju2017grad}. 
A portion of the frequencies and the corresponding amplitudes are selected as the trigger.
Then benign samples are DCT transformed to spectral domain, the amplitudes of frequencies in trigger area is weighted added with the amplitudes in the trigger
After this, the samples are transformed back to RGB domain.

\paragraph{FFT replacement based attack}
The FFT~\cite{heckbert1995fourier} based attacks works similarly to DCT based attacks, but usually separate the real part and imaginary part, and the trigger attaching process usually limited in real part.
Therefore FFT replacement based attack firstly transform benign samples to spectral map via FFT, then replace the real part of amplitudes of certain frequencies to attacker designated values.
Finally, the sample is transformed back to spatial domain.

\paragraph{FFT patching based attack}
The FFT~\cite{heckbert1995fourier} patching based attack also convert the benign samples to spectral domain via FFT, then the real part of amplitudes of certain frequencies are added with a certain value.
Then the samples are inverse transformed to spatial to generate poison samples.

\paragraph{FIBA}
The FIBA~\cite{feng2022fiba} is a FFT based backdoor attack that firstly generate spectral trigger by transform a target sample to spectral domain, then the central area of the amplitude is extracted as the trigger.
when generating the poison samples, the benign samples are FFT transformed to spectral domain, then the amplitude in the trigger area is weighted averaged with the value in the trigger.
After that, the resulting spectral map is inverse transformed to spatial domain.

\subsection{More Discussions}
\label{sec:More Discussions}

\subsubsection{Understanding the Experiment Results of Fitting Invalid Mechanism}
\label{sec:Understanding the Experiment Results of Fitting Invalid Mechanism}
In Section~\ref{sec:Fitting Invalid Mechanism}, we tested the performance of SSTC evaluation framework when fitting poison sample generation process that adopting noise.
Further interpretation to the results is provided by examining how different poisoning mechanisms influence gradient alignment during training.

For relatively sample-agnostic poison sample generation processes, the universal trigger is typically embedded directly in the input space or in a latent space very close to it. 
Consequently, the direction of trigger-induced perturbations is largely consistent across different samples.
As a result, the gradients contributed by poison samples are approximately aligned from the early stages of training, enabling the model to rapidly establish a stable association between the trigger and the target label.

For sample-specific poison sample generation processes, the situation is more subtle.
Here, the universal trigger resides in a latent domain that is substantially farther from the original input space.
Although the trigger is fixed in that latent domain, its concrete manifestation in the input space varies significantly across samples.
As a result, when the model initially encounters these poison samples, the gradients they induce are dispersed in parameter space, leading to a low signal-to-noise ratio for the effective backdoor gradient.
Through sufficient optimization, the model may eventually discover an internal representation in which these gradients become aligned, effectively identifying the latent domain in which the trigger is consistently represented.
This increased difficulty in discovering the trigger’s latent representation is precisely what characterizes higher sample-specificity.

In contrast, when pure noise is used as the trigger, the situation is fundamentally different.
Because the noise is independently and randomly generated for each poison sample, it contains no underlying structure that is shared across samples.
Consequently, no latent domain exists in which these noise-based perturbations can be expressed as a consistent additive trigger.
Under such conditions, regardless of model capacity or training duration, it is impossible for the model to find a representation in which gradients induced by poison samples are aligned.
From this perspective, sample-specificity can be interpreted as the difficulty of discovering the latent domain in which the trigger resides; for pure noise, this difficulty is unbounded.

Based on this reasoning, it is natural to anticipate that when the poison sample generation process is defined as attaching independently generated random noise to each benign sample, the SSTC fitting procedure will fail to reduce the fitting loss as the depths of models \(P\) and \(Q\) increase.
Instead, the optimization will converge to the shortcut solution described in Section~\ref{sec:Perturbation-Normalized Fitting Threshold}

\subsubsection{Understanding the Instability and Basin Effect}
\label{sec:Understanding the Instability and Basin Effect}
In Section~\ref{sec:Experiments on Badnets and Discoveries}, we examined how trigger size in Badnets affect sample-specificity, and discovered some instability and basin effect in SSTC evaluation framework.
Specifically, when evaluating the same poison sample generation process, different independent runs can give different results in various ranges.
Besides, in many cases, the fitting loss of model \(P\) and \(Q\) does not decrease gradually with the model depth increase, but suddenly dropped to be below the threshold when the model depth is sufficient.

The observed instability can be fundamentally attributed to gauge degeneracy inherent in the transformation decomposition.
Since the representation shown in equation~\ref{eq:poi sam gen pro} admits a linear gauge group acting on the latent space, each valid realization of the transformation does not correspond to an isolated minimizer, but rather to an entire continuous equivalence orbit.
Consequently, the SSTC objective is invariant along gauge directions, inducing flat sub-manifolds in parameter space where multiple parameter configurations yield identical functional mappings and identical reconstruction losses.

This intrinsic degeneracy gives rise to broad plateau regions in the optimization landscape.
Within these plateaus, gradients along gauge directions vanish, and the effective curvature is low, resulting in prolonged training phases with minimal apparent progress.
These flat regions are not artifacts of optimization noise, but structural consequences of the equivalence class structure of the transformation itself.

Beyond continuous gauge orbits, the landscape also contains multiple attraction basins associated with structurally distinct yet loss-equivalent realizations of the same mapping \(F\).
Each basin corresponds to a different decomposition regime that is not reachable through continuous gauge transformation, but still represents the same functional behavior at the input–output level.
Once the optimization trajectory enters a suitable basin, curvature in the non-degenerate directions increases, the effective gradient signal strengthens, and the loss rapidly drops below the threshold, producing the observed sudden performance jump.

This combination naturally admits an intuitive analogy to a multi–potential-well energy landscape with broad plateaus.
The plateaus arise from gauge-induced degeneracy, forming extended flat manifolds of equivalent solutions, while the distinct potential wells correspond to separate structural realizations of the same transformation.
Variability in basin volume explains sensitivity to initialization and stochasticity: larger basins are statistically more likely to capture the trajectory, whereas narrower basins require more favorable initial conditions.

Importantly, this instability should not be interpreted as a deficiency of the SSTC measurement framework.
Rather, it reflects an intrinsic geometric property of the transform being measured.
Since sample-specificity is defined over an equivalence class of decompositions under gauge symmetry, the optimization landscape necessarily inherits this degeneracy structure.
Therefore, the presence of plateaus and basin-dependent convergence behavior is a manifestation of the underlying functional redundancy of the poison sample generation process, not an artifact introduced by the SSTC evaluation framework.

\subsubsection{Understanding the Experiment Results of Evaluating Badnets}
\label{sec:Understanding the Experiment Results of Evaluating Badnets}
According to the mechanism of Badnets~\cite{gu2019badnets}, it seems can be easily approximated by model \(P\) and \(Q\) and trigger\(t\) where the model \(P\) and \(Q\) are simply identity transform. 
However there are still nonlinearities in the poison sample generation process.
According to the definition of the poisoning sample generation process described in Equation~\ref{eq:poi sam gen pro}, the trigger introduces specific additive changes to certain fixed components in the latent domain, rather than replacing these components with fixed values. 
In other words, Badnets also exhibits sample-specificity to some extent: the increment applied to the pixel values within the trigger region depends on the original pixel values of that region in each sample. 
For instance, if BadNets replaces the pixel values in the trigger region with 1, then for a pixel originally valued at 0.1, the increment is 0.9, whereas for a pixel originally valued at 0.5, the increment is 0.5.
On the other hand, when the assigned value is close to the upper bound (e.g., 1), all modified pixels move in the increasing direction. 
When the assigned value is close to the lower bound (e.g., 0), all modified pixels move in the decreasing direction. 
In both cases, the transformation behavior is largely uniform and involves little or no conditional branching.
However, when the assigned value lies in a mid-range position (e.g., 0.5), whether a pixel increases or decreases depends on its original value. 
This introduces input-dependent conditional behavior. 
Furthermore, the generated poison samples are typically subjected to a clipping operation to ensure that all pixel values remain within the range \([0, 1]\) , which also introduces additional sample-specific effects. 

Therefore, a completely sample-agnostic poisoning sample generation process almost never exists in practice. 
Regardless of the specific method, some degree of nonlinearity is inevitably introduced, which consequently leads to sample-specific feature.
This also explains why Badnets is not chosen for the experiment in Section~\ref{sec:Sample-Specificity vs Perturbation Intensity}, because the parameter of trigger size and trigger pixel value does not merely scale perturbation magnitude; it changes the conditional structure of the poison sample generation process itself. 
Consequently, it alters the intrinsic transformation rule rather than applying a simple scalar adjustment.

\subsection{Design Choice of SSTC}
\label{sec:Design Choice of SSTC}
In this Section, we introduce two initial design choices that are later abandoned, because they have corresponding internal fatal flaws.

\subsubsection{Why not fit the entire poison sample generation process F?}
At first glance, it may appear natural to directly fit the entire poison sample generation process \(F:\, x_b \mapsto x_p\) using a single neural network and to use the required model capacity as a proxy for sample-specificity. 
However, this design is fundamentally flawed and therefore deliberately abandoned.

The key reason is that \emph{any valid poison sample generation process implicitly contains a unified trigger residing in a latent domain}. 
Crucially, modifying the specific value or representation of \(t\) does not change the degree of sample-specificity.
Therefore, if altering a trigger appearance has affected sample-specificity, then even if the attacker defined this is the "trigger", it is not the trigger described by the unified representation in Equation~\ref{eq:poi sam gen pro}.

Although some attack methods do not explicitly define a trigger, they nevertheless implicitly assume the existence of such a universal latent representation.
For example, Wanet~\cite{nguyen2021wanet} applies a fixed warping field to all samples, which implicitly serves as a universal trigger in a deformation domain. 
Similarly, style-based or appearance-based poisoning methods implicitly assume a latent scalar or vector that represents the strength of a certain visual attribute (e.g., contrast, brightness, or higher-level stylistic factors), and this latent quantity is precisely where the trigger resides.

Consequently, if a single model is used to fit the entire mapping
\begin{equation}
x_p = F(x_b),
\end{equation}
the model must simultaneously (1) approximate the transformations \(T\) and \(IT\), \emph{and} (2) discover and encode the unified trigger \(t\) hidden in the latent domain. 
This inevitably forces the model to allocate a non-negligible portion of its representational capacity to fitting the trigger itself. 
As a result, the measured model complexity conflates two distinct factors: the intrinsic nonlinearity of the transforms \((T, IT)\) and the representational cost of the trigger \(t\). 
The resulting complexity estimate therefore cannot accurately reflect the nonlinear complexity of \(T\) and \(IT\), which is the true source of sample-specificity.

A simple example illustrates this issue. 
Consider two purely sample-agnostic attacks operating in the spatial domain: one adds a constant value to \emph{all} pixels, while the other pastes a fixed image patch onto the input. 
Fitting these two processes with a single model would require vastly different capacities, since fitting a trigger with universal intensity across the image is much simpler than fitting a trigger where each position of the trigger possesses a different value. 
Nevertheless, both attacks are equally sample-agnostic. 
Thus, model capacity in this setting reflects the \emph{complexity} of the trigger rather than the degree of sample-specificity.

For this reason, directly fitting the entire poison sample generation process \(F\) with a single model is unsuitable for measuring sample-specificity. 
A valid evaluation framework must explicitly factor out the unified trigger and ensure that model capacity is devoted exclusively to approximating the nonlinear components of \(T\) and \(IT\). 
This consideration directly motivates the dual-model design adopted in the SSTC framework.

\subsubsection{Why not use one model to fit the T or IT}
Our initial idea was to use a single model to fit the transform \(T\) or \(IT\), but preliminary experiments and followed reasoning proved this idea has fatal flaws and being infeasible.
If one attempts to use a CNN to approximate a specific transform, that transform usually contains both linear and nonlinear components, with the proportion of each differing across transforms. 
Since the linear part does not contribute to sample-specificity yet still increases the approximation cost of a CNN, “the minimum CNN depth required to approximate a transform to a given accuracy” cannot precisely reflect the degree of nonlinearity of the transform, and therefore cannot accurately represent its sample-specificity. 
This is because it is unclear how much of the CNN’s fitting capacity is spent on approximating the linear part of the transform.

On the other hand, setting a baseline for linear transforms is also infeasible, because the information in each dimension or direction is essentially equivalent that different arrangements or combinations merely emphasize different aspects of the same information. 
However, convolutional layers inherently treat different dimension orderings or directional arrangements as distinct information, thereby breaking the equivalence among dimensions. 
Consequently, it is impossible to define a “zero point” of linear transform in advance to remove the linear part, leaving the CNN to fit only the nonlinear part, since convolutional layers naturally do not treat all dimensions or directions equally.

Therefore, it is necessary to design a model architecture that can address the above issues: unifying the treatment of both black-box and white-box poison sample generation methods, separating the linear and nonlinear components, and overcoming the problem of lacking a “zero point” for linear transforms.
These requirement inspired the design of dual-model SSTC evaluation framework.

\end{document}